\documentclass[prc,twocolumn,superscriptaddress,nofootinbib,showpacs,amsmath,amssymb,floatfix]{revtex4-2}
\usepackage[compatibility=false]{caption}
\usepackage{ragged2e}
\usepackage{amsmath}
\usepackage{amsfonts}
\usepackage{graphicx}
\usepackage{units}
\usepackage{url}
\usepackage[normalem]{ulem}
\usepackage{float}
\usepackage{subfig}
\usepackage[dvipsnames]{xcolor}
\usepackage{color}
\usepackage{tabularray}
\usepackage[export]{adjustbox}
\usepackage{placeins}

\usepackage{fontawesome5}
\usepackage{xcolor}
\usepackage{graphicx}
\usepackage{float}
\usepackage{subfig}
\usepackage{svg}
\usepackage{tikz}
\usetikzlibrary{calc}
\usepackage{adjustbox}
\usepackage{lipsum}
\usepackage[colorlinks=true,linkcolor=blue,citecolor=blue,urlcolor=blue]{hyperref}
\usepackage{orcidlink}

\begin{document}


\title{Pion Femtoscopy in Hybrid Simulations for the Beam Energy Scan\\ and the QCD Critical Point }

\author{Vin\'icius S. Fran\c{c}\~ao~\orcidlink{0000-0002-5170-2593}}
\email{silva.vinisp@gmail.com}
\affiliation{Instituto de F\'{i}sica, Universidade de S\~ao Paulo, Rua do Mat\~ao  1371, 05508-090 S\~ao Paulo-SP, Brazil}

\author{Kevin P. Pala~\orcidlink{0000-0002-1677-3476}}
\affiliation{Instituto de F\'{i}sica, Universidade de S\~ao Paulo, Rua do Mat\~ao 1371,  05508-090 S\~ao Paulo-SP, Brazil}
\affiliation{Illinois Center for Advanced Studies of the Universe \& Department of Physics,
University of Illinois Urbana-Champaign, Urbana, Illinois 61801, USA}

\author{André V. Giannini~\orcidlink{0000-0003-0123-6472}}
\affiliation{Faculdade de Ci\^encias Exatas e Tecnologia, Universidade Federal da Grande Dourados, CEP 79804-970, Dourados, MS, Brazil}
\affiliation{Departamento de F\'isica, Universidade do Estado de Santa Catarina, CEP 89219-710 Joinville, SC, Brazil}

\author{Fr\'ed\'erique Grassi~\orcidlink{0000-0003-0932-5998}}
\affiliation{Instituto de F\'{i}sica, Universidade de S\~ao Paulo, Rua do Mat\~ao 1371,  05508-090 S\~ao Paulo-SP, Brazil}

\date{\today}

\begin{abstract}
We investigate pion femtoscopy in central Au+Au collisions at RHIC Beam Energy Scan (BES) energies using the event-by-event hybrid model Smeared \textsc{ampt} + \textsc{praia} + \textsc{BQSsampler} + \textsc{smash}. We consider four equations of state from the BEST Collaboration, one with a smooth crossover and three with a critical point in the 3D Ising universality class with different parametrizations, together with critical scaling of the bulk viscosity. With the model constrained by experimental data, the HBT radii extracted from Gaussian and Lévy fits are compatible with the STAR BES data within experimental uncertainties, and the Lévy index remains stable at $\alpha \approx 1.7$--$1.8$ across $\sqrt{s_{NN}}$ and $\langle m_T \rangle$. We find a weak nonmonotonic energy dependence of $R_o^2-R_s^2$ at higher $\langle m_T \rangle$ even with the crossover-only equation of state, suggesting that such behavior does not by itself require a critical point, although the pronounced enhancement observed at low transverse mass is not reproduced. No appreciable differences are observed between the equations of state in the femtoscopic observables investigated. The same holds for the radii obtained at the switching hypersurface and after resonance decays, indicating that any signal of the critical point is already absent before the hadronic transport stage rather than being washed out by it. This is consistent with the average hydrodynamic trajectories, which pass through the crossover region without reaching the vicinity of the critical point. These results motivate further studies at lower collision energies, particularly in the high baryon-density region accessible, for example, through fixed-target experiments.
\end{abstract}

\maketitle

\section{Introduction}
\label{sec:intro}
The search for signals of a critical end point (CEP) in the Quantum Chromodynamics (QCD) phase diagram brings together experimental and theoretical efforts~\cite{Stephanov:2004wx,Stephanov:2008qz,Bzdak:2019pkr,STAR:2025zdq}. Heavy-ion collisions provide a unique laboratory for exploring the different forms of matter governed by the strong interaction~\cite{BRAHMS:2004adc,PHENIX:2004vcz,PHOBOS:2004zne,STAR:2005gfr}. Hybrid models are widely used to describe these collisions. They generally consist of initial conditions and pre-equilibrium dynamics, followed by hydrodynamic expansion and hadronic rescattering, and each stage plays an important role in describing the particles produced in the final state~\cite{Bass:2000ib,Teaney:2000cw,Petersen:2008dd,Song:2010mg,Heinz:2013th,Bernhard:2019bmu,JETSCAPE:2020shq,Pala:2025qoa}. In this context, much of the physics of QCD matter is encoded in the equation of state.

In the simplest models of the QCD equation of state, the phase diagram has two phases: the quark–gluon plasma (QGP), which forms at high temperatures shortly after the collision, and the hadron gas, into which the QGP turns as it cools during the hydrodynamic evolution \cite{Cabibbo:1975ig,Collins:1974ky,Shuryak:1980tp}. Lattice QCD results show that the transition between these phases is a smooth crossover at low baryon chemical potential $\mu_B$~\cite{Aoki:2006we,HotQCD:2014kol,HotQCD:2018pds,Borsanyi:2010cj}, whereas effective models such as the linear sigma, NJL, and PNJL models~\cite{Gell-Mann:1960mvl,Nambu:1961tp,Fukushima:2003fw} suggest a first-order phase transition at high $\mu_B$~\cite{Asakawa:1989bq,Scavenius:2000qd}. This leads to the conjecture that a CEP exists in the QCD phase diagram~\cite{Asakawa:1989bq,Stephanov:1998dy}.

Many equations of state have been constructed with some of these features  \cite{Hagedorn:1980kb,Cleymans:1985wb,Steinheimer:2010ib,Kolb:2000sd,Hama:2004rr,Hama:2005dz}. Some embed a critical point in the 3D Ising universality class in an equation of state based on lattice QCD~\cite{Kapusta:2021oco,Parotto:2018pwx,Jahan:2026hvs}, since universality arguments indicate that the QCD CEP, whose order parameter is a scalar with an effective $Z_2$ symmetry, belongs to this class~\cite{Berges:1998rc,Halasz:1998qr,Stephanov:1998dy}. 

Femtoscopy, the Hanbury Brown--Twiss (HBT) interferometry in nuclear collisions, is a useful tool to investigate how the equation of state of strongly interacting matter influences the collision dynamics, including potential signatures of a critical point or a first-order phase transition~\cite{Pratt:1986cc,Bertsch:1988db,Bertsch:1989vn}. It gives access to the space--time structure of the pion source through the HBT radii $R_{ij}^2$, which are determined by the second-order moments of the emission function and characterize the homogeneity regions~\cite{Chapman:1994yv,Chapman:1995nz,Sinyukov:1989xz,Akkelin:1995gh,Makhlin:1987gm}. Several studies have compared equations of state with a smooth crossover and with a first-order phase transition. Many find that a first-order transition extends the lifetime of the hydrodynamic stage and increases the HBT radii, whereas a smooth crossover leads to a shorter lifetime and smaller radii~\cite{Rischke:1996em,Li:2008qm,Batyuk:2017smw,Hung:1994eq}. 

HBT radii from identical charged-pion femtoscopy have been measured over a wide range of collision energies~\cite{Lisa:2005dd,Csanad:2024hva}, from SIS18 (HADES)~\cite{HADES:2019lek} and the AGS (E895)~\cite{E895:2000bxp}, through the SPS (NA49, CERES, NA61/SHINE)~\cite{NA49:2007fqa,CERES:2002tur,NA61SHINE:2023qzr,Porfy:2023yii}, to top RHIC energies~\cite{STAR:2004qya,STAR:2009fks,PHENIX:2017ino} and the LHC~\cite{ALICE:2015tra,CMS:2023xyd}. As part of the exploration of the QCD phase diagram, they have also been measured in the STAR Beam Energy Scan (BES)~\cite{STAR:2014shf,Kraeva:2022yyc}. Theoretical efforts to identify the ingredients needed to reproduce the HBT radii range from semi-analytical approaches, such as blast-wave models that suggest an explosive hydrodynamic expansion~\cite{Retiere:2003kf,Zhang:2016tbf}, to hybrid models~\cite{Pratt:2008qv,Soltz:2012rk,Habich:2014jna,Dudek:2014qoa,Naboka:2025yzq,Batyuk:2017smw,Kincses:2025izu,Huang:2025edi,Moreland:2015dvc}, which show that pre-equilibrium dynamics, viscosity, an equation of state with a smooth crossover, and hadronic transport all play important roles in reproducing the experimental data.

Near a critical point, the correlation length $\xi$, which sets the spatial scale over which density fluctuations remain correlated, is expected to diverge~\cite{Stephanov:2004wx,Stephanov:1998dy,Stephanov:1999zu}. Below this scale, the correlations of the order parameter decay slowly, as a power law governed by a critical exponent. Above it, they decay rapidly. The growth of $\xi$ is reflected in thermodynamic quantities such as the $n$th-order baryon susceptibilities $\chi^B_n$~\cite{Stephanov:2008qz}, the compressibility, and the heat capacity, which grow with it. As a consequence, the equation of state becomes softer and the speed of sound decreases. In a collision, however, $\xi$ is limited by the finite size and lifetime of the system, so that the expected critical signals are finite peaks rather than divergences~\cite{Stephanov:1999zu,Son:2004iv}.

In this context, the difference $R_o^2 - R_s^2$, related to the emission duration in analytical and semi-analytical calculations~\cite{Chapman:1994yv,Csorgo:1995bi,Wiedemann:1999qn}, and the ratio $R_o/R_s$ have been investigated experimentally as indirect probes of the duration of pion emission. Since the equation of state influences the lifetime and expansion dynamics of the system, it may also leave signatures in these observables. In particular, the STAR and PHENIX measurements~\cite{STAR:2014shf,PHENIX:2014xme} and a subsequent finite-size-scaling analysis~\cite{Lacey:2014wqa} revealed a nonmonotonic collision-energy dependence of these quantities, with a maximum between $\sqrt{s_{NN}} \approx 20$ and $40$~GeV. This behavior has been interpreted as a possible signature of a critical point. By relating $R_o^2 - R_s^2$ to a thermodynamic susceptibility, Ref.~\cite{Lacey:2014wqa} located the critical point at a temperature $T_{\rm C} = 165$~MeV and a baryon chemical potential $\mu_{B,\rm C} = 95$~MeV. This location, however, lies in a region currently excluded by lattice QCD calculations~\cite{Borsanyi:2025dyp,Stephanov:2006zvm,Giordano:2020huj}.

Femtoscopy has also been connected to criticality through $\alpha$-stable distributions~\cite{GnedenkoKolmogorov1954,Nolan2020Stable}, also known as L\'evy distributions, introduced to describe the particle-emitting source~\cite{Csorgo:2003uv,Csanad:2007fr}. These distributions generalize the Gaussian and allow the shape of the source, through the stability index $\alpha$, to be treated as a fit parameter alongside the HBT radii, revealing non-Gaussian effects. At the critical point, where $\xi$ diverges, the spatial correlation function of the order parameter decays as a power law governed by the critical exponent $\eta$. This led to the conjecture that, in three spatial dimensions, the L\'evy index of the pion source equals the correlation exponent, $\alpha=\eta$, for pions emitted from the vicinity of the critical point~\cite{Csorgo:2005it,Csorgo:2008ayr}. For the 3D Ising universality class one has $\eta\approx 0.036$~\cite{Pelissetto:2000ek}, while for the 3D random-field Ising model $\eta = 0.50\pm0.05$~\cite{Rieger:1995fst}. Hence a value $\alpha\lesssim 0.5$ is expected near the critical point, well below both the Gaussian ($\alpha=2$) and Cauchy ($\alpha=1$) cases. Theoretical studies~\cite{Cimerman:2019tku,Kincses:2022eqq,Korodi:2022ohn,Kincses:2024lnv} have shown that non-critical mechanisms, such as resonance decays and hadronic rescattering, can produce non-Gaussian sources, and the values of $\alpha$ measured experimentally~\cite{PHENIX:2017ino,CMS:2023xyd,NA61SHINE:2023qzr,Porfy:2023yii} lie well above the value conjectured for the critical point.

In this paper, we present a femtoscopic analysis of identical charged pions in central $^{197}$Au+$^{197}$Au collisions at selected BES energies, simulated event by event with a hybrid model using equations of state with and without a critical point in the 3D Ising universality class. The paper is organized as follows. In Sec.~\ref{sec:eos}, we present the equation of state, based on lattice QCD calculations at finite baryon chemical potential, and the method used to include a critical point and a first-order phase transition. In Sec.~\ref{sec:framework}, we describe the hybrid model. In Sec.~\ref{sec:femtoscopy}, we describe how the event-averaged three-dimensional two-pion correlation function is computed in the Bertsch--Pratt (out--side--long) coordinate system from the momenta and emission points of the pions, and how the HBT radii, the correlation strength $\lambda$, and the L\'evy index $\alpha$ are extracted from Gaussian and L\'evy fits. In Sec.~\ref{sec:results}, we present the results of the simulations. Finally, in Sec.~\ref{sec:conclusions}, we summarize our main results and discuss perspectives for future investigations.

\section{An Equation of State exhibiting a Critical End Point}
\label{sec:eos}
The equation of state used in our simulations is the one developed by the BEST Collaboration~\cite{Parotto:2018pwx,Karthein:2021nxe,Mroczek:2020rpm}. It is based on lattice QCD results extended to finite baryon chemical potential through a Taylor expansion and incorporates a critical point in the three-dimensional Ising universality class~\cite{Pelissetto:2000ek}. Its main ingredients are summarized below.

A transition curve in the $(T,\mu_B)$ plane is chosen and the position of the critical point can be varied along it. The portion of the curve beyond the critical point (large $\mu_B$) defines the first-order transition line. Lattice QCD determines the transition temperature at $\mu_B=0$, $T_0=155~\mathrm{MeV}$, as well as the curvature of the crossover line, obtained from calculations at small (or imaginary) $\mu_B$~\cite{Bellwied:2015rza,Bonati:2015bha,Cea:2015cya}. The transition curve is then extended to finite $\mu_B$ through the leading-order expansion

\begin{equation}
    T_{\rm TR}(\mu_B) = T_{\rm 0}-\kappa T_{\rm 0}\left(\frac{\mu_B}{T_0}\right)^2\,,
    \label{eq:transition-curve}
\end{equation}
where $\kappa \approx 0.0149$. Once the critical baryon chemical potential $\mu_{B,\rm C}$ is specified, the transition curve determines the critical temperature, $T_{\rm C} = T_{\rm TR}(\mu_{B,\rm C})$. Critical behavior is incorporated through a linear mapping between the variables of the three-dimensional Ising model and the thermodynamic coordinates of QCD, given by
\begin{align}
    \frac{T-T_{\rm C}}{T_{\rm C}}
    &=
    w\left(\rho r\sin\alpha_1+h\sin\alpha_2\right), \label{eq:ising-map-t}\\
    \frac{\mu_B-\mu_{B,\rm C}}{T_{\rm C}}
    &=
    w\left(-\rho r\cos\alpha_1-h\cos\alpha_2\right).
    \label{eq:ising-map-mub}
\end{align}
The variables $r$ and $h$ correspond to the reduced-temperature and magnetic-field directions of the Ising model, respectively. The critical point lies at $r=h=0$, and the first-order transition occurs along $h=0$ for $r<0$. The angles $\alpha_1$ and $\alpha_2$ specify the orientations of the $r$ and $h$ axes in the $(T,\mu_B)$ plane, with $\alpha_1$ fixed by the tangent to the transition curve at the critical point. The parameters $w$ and $\rho$ control the scale of the mapping, where $w$ sets the overall scale of both critical directions, and thus the magnitude of the critical contributions to thermodynamic quantities and their extent in the $(T,\mu_B)$ plane, while $\rho$ sets the scale of the $r$ direction relative to the $h$ direction, controlling the anisotropy of the critical region.

The pressure is schematically written as
\begin{equation}
    P(T,\mu_B)=P_{\rm LAT}(T,\mu_B)+P_{\rm IS}(r(T,\mu_B),h(T,\mu_B)),
    \label{eq:pressure}
\end{equation}
where $P_{\rm LAT}$ is the regular contribution determined from the lattice QCD Taylor expansion coefficients, and $P_{\rm IS}$ is the singular contribution associated with the critical point of the three-dimensional Ising model~\cite{Parotto:2018pwx}. The remaining thermodynamic quantities follow from derivatives of the pressure with respect to $T$ and $\mu_B$,
\begin{align}
    &s = \frac{\partial P}{\partial T}, \label{eq:eos-entropy}\\
    &n_B = \frac{\partial P}{\partial \mu_B}, \label{eq:eos-baryon}\\
    &\epsilon = -P + Ts+ \mu_B n_B, \label{eq:eos-energy}\\
    &c_s^2 = \left(\frac{\partial P}{\partial \epsilon}\right)_{s/n_B}, \label{eq:eos-sound-speed}
\end{align}
where $s$ is the entropy density, $n_B$ is the net baryon density,  $\epsilon$ is the energy density, and $c_s$ is the speed of sound.

The equation of state also provides the correlation length $\xi$, whose critical contribution is obtained from the 3D Ising model as~\cite{Karthein:2021nxe}
\begin{align}
    &\xi = f\,|M|^{-\nu/\beta}\sqrt{|g(x)|}, \label{eq:correlation-length}\\
    &x = \frac{|r|}{|M|^{1/\beta}}, \label{eq:scaling-variable}
\end{align}
where $M(r,h)$ is the Ising magnetization, $\beta$ and $\nu$ are critical exponents, and $f$ is a non-universal constant with dimension of length, set to $f = 1$~fm. For the 3D Ising universality class, $\beta=0.326$ and $\nu=0.63$~\cite{Pelissetto:2000ek}. The universal scaling function $g(x)$ accounts for the dependence of $\xi$ on the direction from which the critical point is approached in the $(r,h)$ plane and keeps $\xi$ finite away from it.

\subsection{Critical Point Location}
\label{sec:eos-location}

Lattice QCD results at small baryon chemical potential constrain where a critical point can appear. The radius of convergence of the Taylor expansion of the pressure around $\mu_B=0$ is set by the singularity closest to the origin in the complex $\mu_B$ plane~\cite{Stephanov:2006zvm}. Since a critical point is itself a singularity on the real $\mu_B$ axis, it cannot lie within this radius, which therefore provides a lower bound on its location. Some current lattice calculations extend the equation of state up to $\mu_B/T \approx 3.5$, with no sign of criticality~\cite{Borsanyi:2021sxv}. A critical point at $\mu_B < 450$~MeV has been excluded at the $2\sigma$ level~\cite{Borsanyi:2025dyp}. Extrapolations of lattice data place a possible critical point at $T \approx 100$--$115$~MeV and $\mu_B \approx 430$--$600$~MeV~\cite{Clarke:2024ugt,Shah:2024img}. In this work, we use the benchmark parameters of Refs.~\cite{Parotto:2018pwx,Mroczek:2020rpm},  where
the critical point lies outside the $\mu_B/T \lesssim 2$ region~\cite{Bazavov:2017dus}. 

\subsection{Equation of State Configurations}
\label{sec:eos-configurations}

In addition to the crossover-only (CO) equation of state, we consider three configurations with a critical point, listed in Table~\ref{tab:eos-parameters}. The first (CEP~1) follows the equation of state constructed in Ref.~\cite{Parotto:2018pwx}, with the critical point located at $(T_{\rm C}, \mu_{B,\rm C}) = (143.2, 350)$~MeV. The second (CEP~2) keeps the same critical point location but uses $w=0.5$ and $\rho=4$, another set of parameters allowed by the stability constraints discussed in Ref.~\cite{Parotto:2018pwx}. In the third (CEP~3), the critical point is moved to $(T_{\rm C}, \mu_{B,\rm C}) = (138, 420)$~MeV, following one of the equations of state constructed in Ref.~\cite{Mroczek:2020rpm}.

\begin{table}[!htpb]
    \centering
    \caption{Parameters of the equations of state used in this work.}
    \label{tab:eos-parameters}
    \begin{tabular}{c|cccc}
        \hline
        $\quad \quad \quad$& \multicolumn{4}{c}{Equation of State}\\
       \cline{2-5}
        & $\quad$ CO $\quad$ & CEP~1 & CEP~2 & CEP~3 \\
        \hline
        \hline
        $\mu_{B,\rm C}$ & --- & 350~MeV & 350~MeV & 420~MeV \\
        $T_{\rm C}$      & --- & 143.2~MeV & 143.2~MeV & 138~MeV \\
        $w$                     & --- & 1 & 0.5  & 0.5     \\
        $\rho$                  & --- & 2  & 4     & 0.5    \\
        $\alpha_1$        & --- & 3.85$^\circ$ & 3.85$^\circ$ & 4.6$^\circ$      \\
        $\alpha_2 - \alpha_1$ & --- & 90$^\circ$ & 90$^\circ$ & 90$^\circ$\\
        \hline
        \hline
    \end{tabular}
\end{table}
\begin{figure}[!htpb]
    \centering
    \subfloat[CO $\times$ CEP~1]{%
        \includegraphics[width=\linewidth]{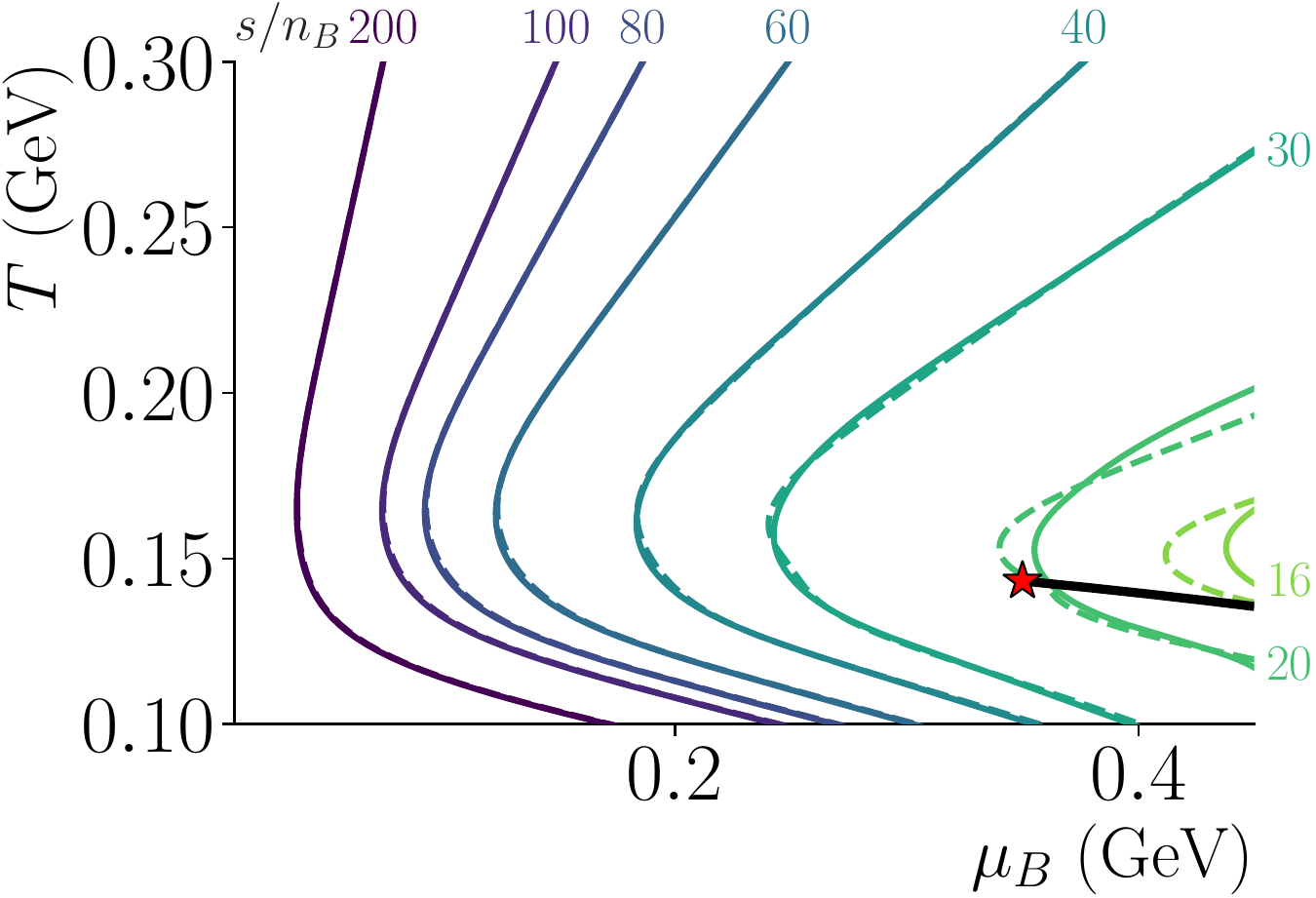}\label{fig:snb-cep1}}\\
    \subfloat[CO $\times$ CEP~2]{%
        \includegraphics[width=\linewidth]{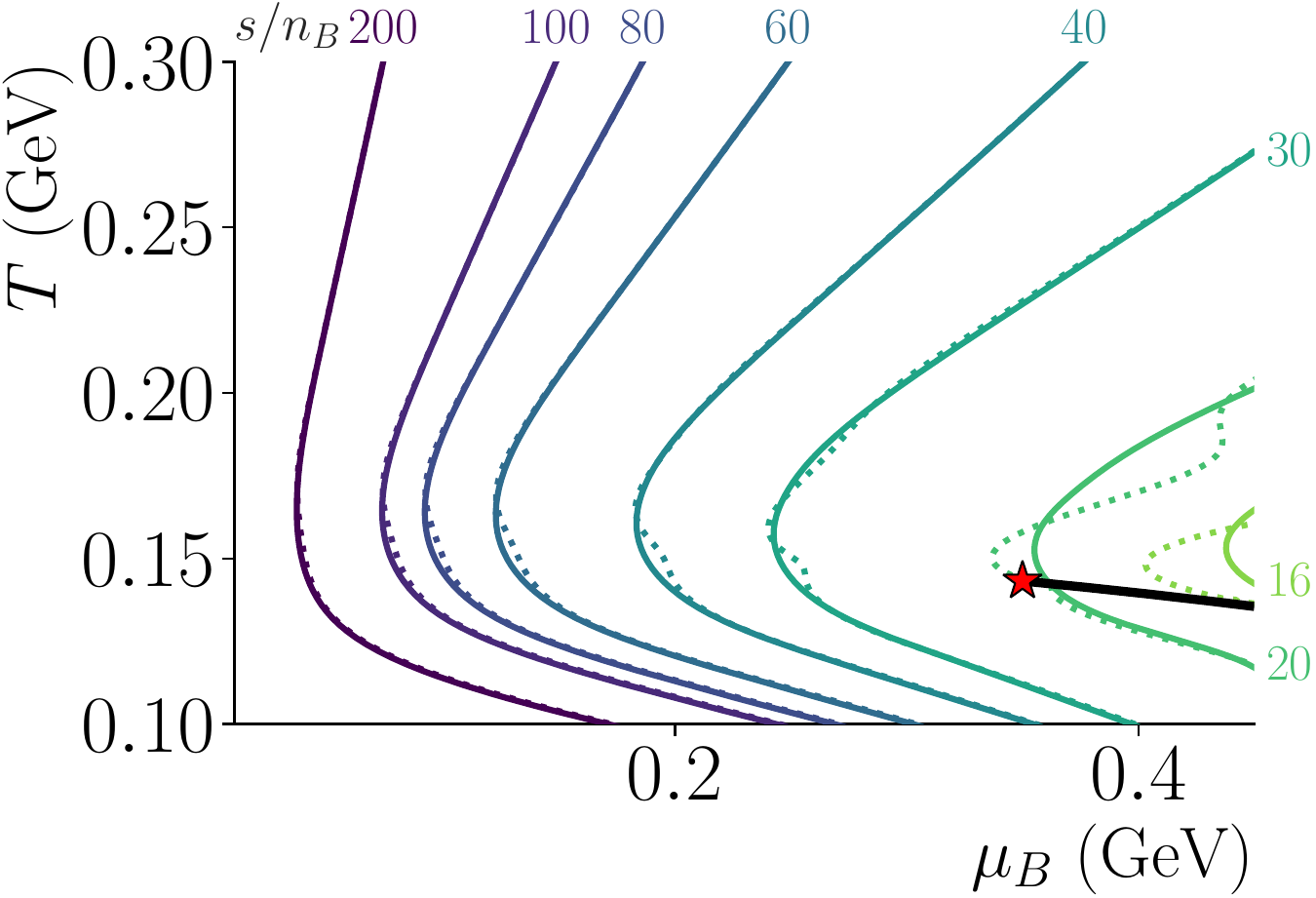}\label{fig:snb-cep2}}\\
    \subfloat[CO $\times$ CEP~3]{%
        \includegraphics[width=\linewidth]{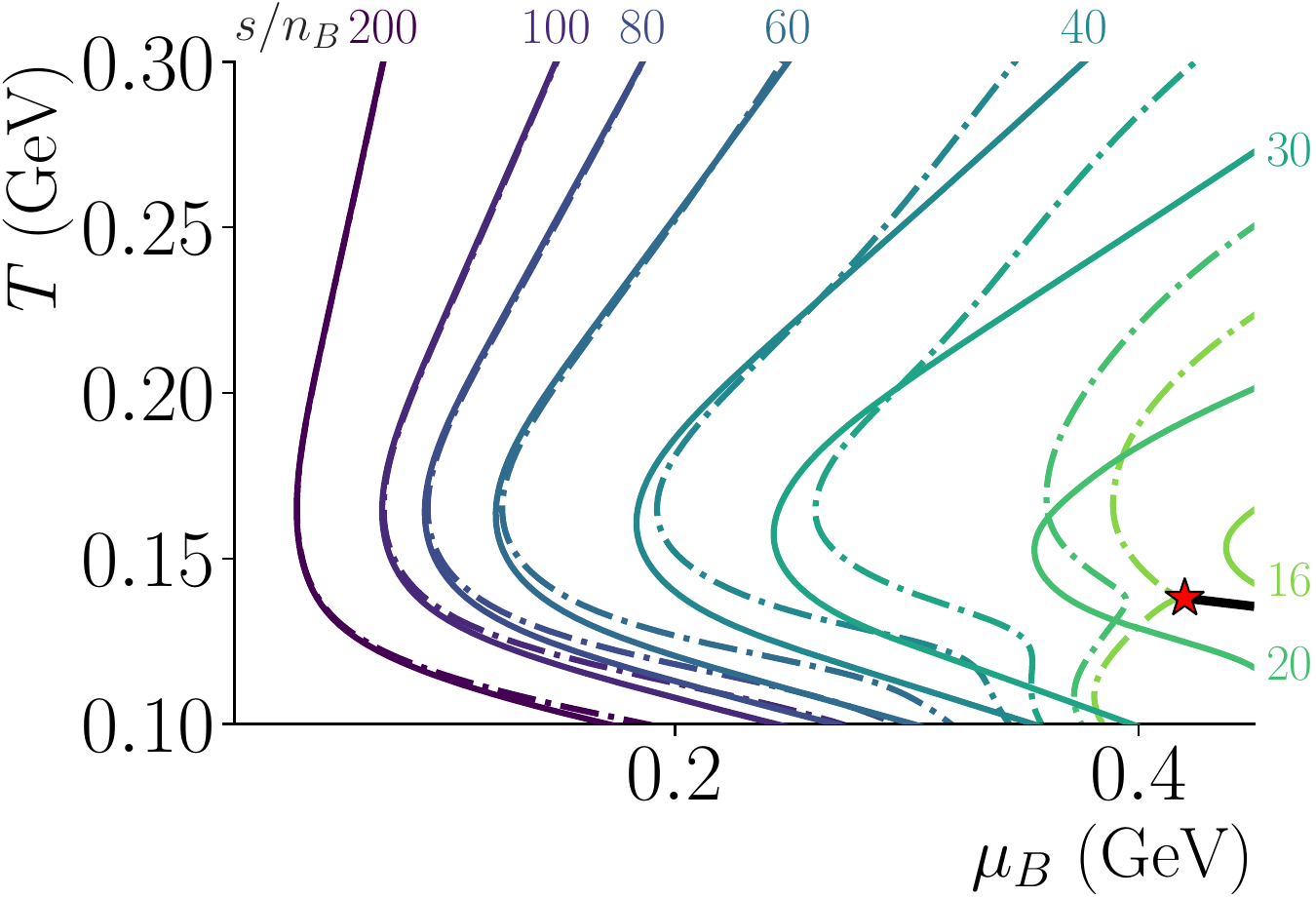}\label{fig:snb-cep3}}
    \caption{Curves of constant $s/n_B$ for the equations of state listed in Table~\ref{tab:eos-parameters}. Each panel compares the crossover-only equation of state (solid lines) with one equation of state with a critical point: \protect\subref{fig:snb-cep1} CEP~1 (dashed lines),  \protect\subref{fig:snb-cep2} CEP~2 (dotted lines), and \protect\subref{fig:snb-cep3} CEP~3 (dash-dotted lines). Numbers give the value of $s/n_B$ for each curve. In each panel, the red star marks the critical point and the solid black line the first-order phase transition.}
    \label{fig:snb}
\end{figure}

Figure~\ref{fig:snb} shows contours of constant entropy per baryon, $s/n_B$, for the equations of state listed in Table~\ref{tab:eos-parameters}. This quantity is of interest because, in ideal fluids, entropy and baryon
number are conserved, so that curves of constant $s/n_B$ (isentropes)
describe the trajectories followed by the fluid in the phase diagram
\cite{Stephanov:1998dy}. In viscous fluids, entropy is
produced and $s/n_B$ is no longer constant, so that the trajectories can
deviate appreciably from the isentropes (see Ref.~\cite{Dore:2022qyz}). These curves nevertheless remain a useful qualitative guide to the system's
evolution. Including a critical point in the equation of state distorts these contours near the transition line, an effect known as \textit{critical lensing}~\cite{Dore:2022qyz}. The critical lensing becomes slightly stronger from configuration CEP~1 (Fig.~\ref{fig:snb-cep1}) to CEP~2 (Fig.~\ref{fig:snb-cep2}), which share the same critical point location, and much stronger for configuration CEP~3 (Fig.~\ref{fig:snb-cep3}), where both the location and the values of the parameters $w$ and $\rho$ differ.

\section{Framework for a Hybrid Model}
\label{sec:framework}

In this section, we present the hybrid model used to describe central $^{197}$Au+$^{197}$Au collisions at selected energies of the RHIC Beam Energy Scan program \cite{STAR:2017sal,STAR:2019vcp,STAR:2017idk,STAR:2016vqt,STAR:2014shf}. We adopt natural units, $c = \hbar = k_B = 1$, and Milne coordinates $x^\mu = (\tau, x, y, \eta_S)$, with $t = \tau \cosh \eta_S$ and $z = \tau \sinh \eta_S$, so that
\begin{align}
    \tau = \sqrt{t^2 - z^2},  \quad \eta_S = \text{atanh}\left(\frac{z}{t}\right),
\label{eq:milne-coordinates}
\end{align}
where $\tau$ plays the role of time. With the $(+,-,-,-)$ signature, the metric is
\begin{align}
    &g_{\mu \nu} = \text{diag}(1, -1, -1, -\tau^2),
    \label{eq:metric}
\end{align}
and, consequently, $\sqrt{-g} = \tau$. The non-zero Christoffel symbols are $\Gamma^0_{33} = \tau$ and $\Gamma^{3}_{03} = \Gamma^{3}_{30} = 1/\tau$

\subsection{Initial Conditions and Pre-Equilibrium}
\label{sec:initial-conditions}

The initial conditions and the pre-equilibrium phase are generated with the \textit{A Multi-Phase Transport} (\textsc{ampt}) model~\cite{Lin:2004en,Zhang:1999bd,Wang:1991hta,Lin:2001zk,Zhang:1997ej}. Although this model can simulate the full collision, we use only its initial modules, which provide a fluctuating (3+1)D partonic initial condition and its early-time evolution. We stop this evolution at a proper time $\tau_0$, at which the system is assumed to transition to hydrodynamics. The partons, characterized by their space-time positions $x^\mu$, momenta $p^\mu$, and baryon charges, are then converted into continuous hydrodynamic fields through a smearing procedure \cite{Fu:2020oxj,Chattopadhyay:2017bjs},
\begin{align}
    &T^{\mu\nu}(x,y,\eta_S)=K\sum_{i=\mathrm{partons}}\frac{p_i^\mu p_i^\nu}{p_i^0}\,\phi_i(x,y,\eta_S), \label{eq:preeq-tmunu}\\
    &J_B^\mu(x,y,\eta_S)=\sum_{i=\mathrm{partons}}\frac{Q_ip_i^\mu}{p_i^0}\,\phi_i(x,y,\eta_S), \label{eq:preeq-current}
\end{align}
where $T^{\mu \nu}$ is the energy-momentum tensor, $J_B^\mu$ is the baryon current, $Q_i$ is the baryon charge of the $i$-th parton, and $\phi_i$ is a Gaussian profile,
\begin{equation}
\begin{split}
&\phi_i(x,y,\eta_S) =
\frac{1}{(2\pi)^{3/2}\sigma_r^2\tau_0\sigma_{\eta_S}} \times \\
& \exp\left[
-\frac{(x-x_i)^2+(y-y_i)^2}{2\sigma_r^2}
-\frac{(\eta_S-\eta_{S,i})^2}{2\sigma_{\eta_S}^2}
\right].
\end{split}
\label{eq:preeq-profile}
\end{equation}
The parameters $K$, $\sigma_r$, and $\sigma_{\eta_S}$ are tuned to experimental data (Sec.~\ref{sec:results}). The energy-momentum tensor $T^{\mu\nu}$ and the baryon current $J_B^\mu$ are then expressed in terms of hydrodynamic quantities through Landau matching 
\begin{align}
    &T^{\mu \nu} = \epsilon u^\mu u^\nu - (P+\Pi)\Delta ^{\mu \nu} +\pi^{\mu \nu}, \label{eq:tmunu-decomposition}\\
    &J^\mu_B = n_B u^\mu + V^\mu_B, \label{eq:current-decomposition}
\end{align}
where $\Pi$ is the bulk pressure, $\pi^{\mu \nu}$ is the shear-stress tensor, $u^\mu$ is the four-velocity, and $V_B^\mu$ is the baryon diffusion current. The projector orthogonal to the four-velocity is $\Delta^{\mu \nu} = g^{\mu \nu} - u^\mu u^\nu$. The \textsc{ampt} code is available on the \textsc{ampt} website~\cite{amptwebsite}, and the code used for the smearing is available on \faGithub~\texttt{GitHub}~\cite{amptgenesisgithub}.

\subsection{(3+1)D Viscous Relativistic Hydrodynamic Evolution}
\label{sec:hydro}

The subsequent viscous hydrodynamic evolution is performed with the code \textsc{praia} \cite{Francao:2026zed,Francao:2026fcj}. \textsc{{\bf P}raia} is a viscous {\bf R}esistive m{\bf A}gnetohydrodynam{\bf I}cs simul{\bf A}tor, based on the Smoothed Particle Hydrodynamics (SPH) method~\cite{Lucy:1977zz,Gingold:1977sh}. Originally designed to explore the QCD phase diagram, \textsc{praia} solves the equations of relativistic viscous hydrodynamics, supports equations of state at finite baryon chemical potential, and now also includes Maxwell's equations, enabling studies of relativistic viscous resistive magnetohydrodynamics. The  \textsc{praia} code is available on \faGithub~\texttt{GitHub}~\cite{praiagithub}.

\subsubsection{Viscous Hydrodynamics Equations}
\label{sec:hydro-equations}

The (3+1)D viscous hydrodynamic equations are
\begin{align}
& D \epsilon + (\epsilon + P + \Pi)\theta - \pi^{\mu\nu} \sigma_{\mu \nu}
= 0, \label{eq:hydro-energy}\\
&(\epsilon + P + \Pi) D u^\alpha
- \nabla^\alpha (P + \Pi)
+ \Delta^{\alpha}_{\ \nu} d_\mu \pi^{\mu\nu} = 0, \label{eq:hydro-momentum}\\
& D n_B + n_B \theta + d_\mu V^\mu_B= 0, \label{eq:hydro-baryon}
\end{align}
which follow from the conservation laws $d_\mu T^{\mu \nu} = 0$ and $d_\mu J^\mu_B = 0$~\cite{Denicol:2021clh}. Here $d_\mu$ is the covariant derivative, $D= u^\mu d_\mu$ is the comoving derivative, and $\nabla^\mu = \Delta^{\mu \nu}d_\nu$ is the space-like gradient. The expansion rate is $\theta = \nabla _\mu u^\mu = d_\mu u^\mu$, since $u_\mu D u^\mu = 0$, and the shear tensor is $\sigma^{\mu \nu} = \Delta^{\mu \nu \alpha \beta}d_\alpha u_\beta$, where $\Delta^{\mu \nu \alpha \beta} = \frac{1}{2}\left(\Delta^{\mu \alpha } \Delta^{\nu \beta} + \Delta^{\mu \beta}\Delta^{\nu \alpha}\right) -  \Delta^{\mu \nu}\Delta^{\alpha \beta}/(\mathcal D-1)$ is the double-symmetric traceless projector orthogonal to the four-velocity and $\mathcal D = 4$ is the space-time dimension.  

\textsc{praia} evolves Eqs.~\eqref{eq:hydro-energy}, \eqref{eq:hydro-momentum}, and \eqref{eq:hydro-baryon}, neglecting baryon diffusion. Electromagnetic fields are not included in this work.

\subsubsection{Dynamic Equations for Bulk and Shear}
\label{sec:hydro-dissipative}


The relativistic Navier--Stokes equations~\cite{Landau}, a first-order gradient expansion around local equilibrium, are acausal and unstable~\cite{Hiscock:1985zz,Denicol:2021clh}. Second-order theories such as Israel--Stewart~\cite{Israel:1979wp} fix this by promoting the dissipative currents to dynamical variables that relax toward their Navier--Stokes values over a finite time. This restores causality and stability in the linear regime. DNMR theory~\cite{Denicol:2021clh,Denicol:2012cn} belongs to this class and derives these equations systematically from the Boltzmann equation. More recently, BDNK theory~\cite{Bemfica:2020zjp,Kovtun:2019hdm} has shown that a general choice of hydrodynamic frame achieves causality and stability already at first order, with no new degrees of freedom. 

For simplicity, \textsc{praia} implements equations based on Israel--Stewart theory~\cite{Israel:1979wp,Noronha-Hostler:2013gga,Denicol:2012cn},
\begin{align}
    &\tau_\Pi (\text D \Pi + \theta \Pi) + \Pi = -\zeta \theta, \label{eq:bulk-evolution}\\
    &\tau_\pi (\Delta^{\mu \nu}_{\alpha \beta} \text D\pi^{\alpha \beta} + \frac{4}{3}\theta\pi^{\mu \nu} )+ \pi^{\mu \nu} = 2\eta \sigma^{\mu \nu}, \label{eq:shear-evolution}
\end{align}
where $\tau_\Pi$ and $\tau_\pi$ are the relaxation times, and $\zeta$ and $\eta$ are the bulk and shear viscosity coefficients.  
Since large initial dissipative fields can lead to instabilities and acausal behavior~\cite{ExTrEMe:2023nhy,Plumberg:2021bme}, they are set to zero at the beginning of the hydrodynamic evolution.  

\subsubsection{Transport Coefficients and Critical Scaling}
\label{sec:hydro-transport}

The transport coefficients are chosen as
\begin{align}
    &\frac{\eta T}{\epsilon + P} = \frac{1}{4\pi}, \label{eq:shear-viscosity}\\
    &\frac{\zeta T}{\epsilon + P} = \frac{8\pi}{15}\left(\frac{1}{3}-c_s^2\right)^2, \label{eq:bulk-viscosity}
\end{align}
where the value of the shear viscosity corresponds to the AdS/CFT result for $\eta/s$~\cite{Kovtun:2004de}, generalized to finite baryon chemical potential through the substitution $s \to (\epsilon+P)/T$~\cite{Plumberg:2024leb,Pala:2025qoa}. The bulk viscosity follows the parametrization adopted in Ref.~\cite{Plumberg:2024leb}.
For the simulations using the equations of state with a critical point, we implement a critical scaling of the bulk viscosity, $\zeta \sim \xi^{z-\alpha_c/\nu}$, obtained for the liquid--gas critical point~\cite{Onuki:1997njj} and adapted to the QCD critical point, whose static universality class is that of the 3D Ising model and whose dynamic universality class is that of model H~\cite{Son:2004iv,Moore:2008ws,Monnai:2016kud}. Among the possible parametrizations of this enhancement~\cite{Monnai:2016kud,Martinez:2019bsn}, we adopt
\begin{equation}
    \frac{\zeta T}{\epsilon + P}=\frac{8\pi}{15}\left(\frac{1}{3}-c_s^2\right)^2\left(1+\left(\frac{\xi}{\xi_0}\right)^{z-\frac{\alpha_c}{\nu}}\right),
    \label{eq:bulk-critical-scaling}
\end{equation}
with $\xi_0=1$~fm. For the 3D Ising universality class, the static critical exponents are $\alpha_c \approx 0.11$ and $\nu \approx 0.63$~\cite{Pelissetto:2000ek}. Taking the dynamic critical exponent of model H to be $z=3$~\cite{Son:2004iv} yields $z-\alpha_c/\nu \approx 2.83$. We do not include critical scaling in the shear viscosity, since its divergence is very weak, $\eta \sim \xi^{0.05}$~\cite{Martinez:2019bsn}.

The relaxation times are chosen as
\begin{align}
    &\frac{\tau_\pi(\epsilon + P)}{\eta} = 5, \label{eq:shear-relaxation-time}\\
    &\frac{\tau_\Pi(\epsilon + P)}{\zeta}\left(\frac{1}{3}-c_s^2\right)^2 = \frac{1}{15}, \label{eq:bulk-relaxation-time}
\end{align}
the values obtained in the 14-moment approximation of the Boltzmann equation~\cite{Denicol:2014vaa}. Since $\tau_\Pi \propto \zeta$, the bulk relaxation time also grows as $\xi^{z-\alpha_c/\nu}$ near the critical point.

\subsection{Particlization and Afterburner}
\label{sec:particlization}
 The transition from the hydrodynamic description to hadronic transport, a process called switching, takes place when the fluid cools down to a prescribed switching energy density $\epsilon_{SW}$. The points $(\tau, x, y, \eta_S)$ at which this condition is met form the switching hypersurface $\Sigma : \epsilon(\tau, x, y, \eta_S) = \epsilon_{SW}$, and the dynamical and thermodynamic information on it is used to convert the fluid into individual physical particles, a process called particlization. This is done with the \textsc{BQSsampler}~\cite{Pala:2025qoa}, which samples particles according to the Cooper--Frye formula~\cite{Cooper:1974mv}
\begin{equation}
   E \frac{d^3N}{d^3p} = \int_\Sigma d\sigma \cdot p f(x,p),
   \label{eq:cooper-frye}
\end{equation}
where $p$ is the particle momentum and $f(x,p)$ is the phase-space distribution, which includes viscous corrections~\cite{Pala:2026hjq}. Finally, hadronic scatterings and decays are simulated with \textsc{smash}~\cite{SMASH:2016zqf,Sciarra:2024gcz}, which solves the relativistic Boltzmann equation
\begin{equation}
    p_i^\mu \partial_\mu f_i(x,p) = C_i^{\rm coll},
    \label{eq:boltzmann}
\end{equation}
where $f_i(x,p)$ is the time-dependent phase-space distribution of species $i$ and $C_i^{\rm coll}$ is the collision term.

Both the \textsc{BQSsampler} and \textsc{smash} codes are available on \faGithub~\texttt{GitHub}~\cite{bqssamplergithub,smashgithub}.

\section{Event-by-Event Femtoscopy}
\label{sec:femtoscopy}

We compute the HBT radii through the interferometry of identical particles produced at the end of the collision. In the Bertsch--Pratt (out--side--long) coordinate system~\cite{Pratt:1986cc,Bertsch:1988db,Bertsch:1989vn}, evaluated in the longitudinally co-moving system (LCMS)~\cite{Csorgo:1991ej}, the event-averaged correlation function is calculated as

\begin{equation}
    C(k_T,q_o,q_s,q_l)
    =
    \frac{
    \sum_e A_e(k_T,q_o,q_s,q_l) 
    }{
    \sum_e B_e(k_T,q_o,q_s,q_l) 
    },
    \label{eq:correlation-function}
\end{equation}
where the sums run over all events~\cite{Kisiel:2006is}. For a given event $e$, the numerator is computed from pairs of identical particles as
\begin{equation}
    A_e(k_T,q_o,q_s,q_l)
    =
    \sum_{i }\sum_{j\neq i }
    \Theta_{ij}(k_T,q_o,q_s,q_l)
    \, |\Psi_{ij}|^2,
    \label{eq:correlation-numerator}
\end{equation}
that is, the projected particle pair distribution $N_2(p_1, p_2)$ for each event $e$, while the denominator is given by
\begin{equation}
    B_e(k_T,q_o,q_s,q_l)
    =
    \sum_{i }\sum_{j\neq i }
    \Theta_{ij}(k_T,q_o,q_s,q_l),
    \label{eq:correlation-denominator}
\end{equation}
that is, the projected single particle distribution product $N_1(p_1)N_1(p_2)$. The indices $i$ and $j$ run over the particles of the event, and $\Theta_{ij}$ selects particle pairs belonging to a given bin in pair transverse momentum and relative momentum, that is,
\begin{equation}
\begin{split}
&\Theta_{ij}(k_T,q_o,q_s,q_l)
=\ 
\Theta_{\Delta k_T}
\left(
k_T - \frac{|\vec{p}_{T,i}+\vec{p}_{T,j}|}{2}
\right)\times  \\
&\qquad \Theta_{\Delta q_o}(q_o-Q_{o,ij}) \Theta_{\Delta q_s}(q_s-Q_{s,ij}) \times\\
&\qquad \Theta_{\Delta q_l}(q_l-Q_{l,ij}),
\end{split}
\label{eq:bin-selector}
\end{equation}
where
\begin{equation}
    \Theta_{\Delta x}(x) = \left\{
    \begin{split}
        &1, \quad |x| \leq \Delta x/2,\\
        &0, \quad |x| > \Delta x/2,
    \end{split}
    \right.
    \label{eq:bin-window}
\end{equation}
$\vec p_T$ is the transverse momentum, and, for each particle pair with four-momenta $p_i, p_j$ and four-positions $x_i, x_j$, we define
\begin{align}
    Q_{ij} = p_i-p_j, \quad \delta x_{ij} = x_i-x_j, 
\end{align}
and $Q_{o,ij}$, $Q_{s,ij}$, and $Q_{l,ij}$ are the out, side, and long components of $Q_{ij}$, respectively, and $\Delta q_{o,s,l}$ and $\Delta k_T$ are the bin widths. 
The two-boson wave function $\Psi_{ij}$, symmetrized according to Bose--Einstein statistics and neglecting final-state interactions, 
\begin{align}
    \Psi_{ij} = \frac{\exp(\frac{i}{2}Q_{ij} \cdot \delta  x_{ij})+ \exp(-\frac{i}{2}Q_{ij} \cdot \delta  x_{ij})}{\sqrt{2}} \label{eq:pair-wavefunction},
\end{align}
and its squared modulus are $|\Psi_{ij}|^2 = 1+\cos\left(Q_{ij} \cdot \delta  x_{ij}\right)$. The correlation function is then fitted assuming a Lévy-stable source~\cite{Csorgo:2003uv},
\begin{equation}
    \begin{split}
        &C(k_T,q_o,q_s,q_l)
        = 1+\lambda(k_T)\times\\
        &\exp\left\{
        -\left[q_o^2 R_o^2(k_T)
        +q_s^2 R_s^2(k_T)
        +q_l^2 R_l^2(k_T)\right]^\frac{\alpha}{2}
        \right\},
    \end{split}
    \label{eq:levy-fit}
\end{equation}
where $R_o(k_T)$, $R_s(k_T)$, and $R_l(k_T)$ are the HBT radii in the out, side, and long directions, and $\lambda(k_T)$ is the correlation strength. When $\alpha =2$, the fit reduces to the Gaussian case~\cite{Chapman:1995nz}. 

\section{Results and Discussion}
\label{sec:results}

We simulate central (0--5\%) $^{197}$Au+$^{197}$Au collisions with the hybrid model Smeared \textsc{ampt}~\cite{Lin:2004en,Zhang:1999bd,Wang:1991hta,Lin:2001zk,Zhang:1997ej,Fu:2020oxj,Chattopadhyay:2017bjs} + \textsc{praia}~\cite{Francao:2026zed,Francao:2026fcj} + \textsc{BQSsampler}~\cite{Pala:2025qoa} + \textsc{smash}~\cite{SMASH:2016zqf,Sciarra:2024gcz} described in Sec.~\ref{sec:framework}, with the equation of state of the BEST Collaboration~\cite{Parotto:2018pwx,Karthein:2021nxe,Mroczek:2020rpm} in the configurations presented in Sec.~\ref{sec:eos}.

\subsection{Configuration}
\label{sec:results-configuration}

The selected energies are $\sqrt{s_{NN}} = 200$, $62.4$, $39$, $27$, $19.6$, $14.5$, $11.5$, and $7.7$~GeV. The centrality was determined with an adaptation of the \texttt{RefMult} method~\cite{STAR:2022nvh}, in which events are classified by their charged-particle multiplicity at midrapidity. Since the experimental \texttt{RefMult} is measured from final-state particles, we use instead the pseudorapidity multiplicity $dN/d\eta$ integrated over $|\eta| < 0.5$ obtained at the end of the \textsc{ampt} stage. For each collision energy, $10^4$ \textsc{ampt} events were generated and sorted according to this multiplicity, and the 0--5\% centrality class corresponds to the events with the highest values. From this class, 100 events were selected and evolved through the subsequent stages of the hybrid model. The same 100 initial conditions were used for all equation of state configurations. The pre-equilibrium parameters of Eqs.~\eqref{eq:preeq-tmunu}--\eqref{eq:preeq-profile} are listed in Table~\ref{tab:preeq-parameters}. They were tuned to reproduce the rapidity distributions of identified particles and the pseudorapidity distributions of charged particles, except for the initial time $\tau_0$, which follows Ref.~\cite{Fu:2020oxj} and is based on the overlap time of the colliding nuclei~\cite{Karpenko:2015xea}.

\begin{table}[H]
    \centering
    \caption{Parameters used for the Smeared-\textsc{ampt} pre-equilibrium stage.}
    \label{tab:preeq-parameters}
    \begin{tabular}{||r|c c c c c c c c||}
        $\sqrt{s_{NN}} $ (GeV) 
        & 7.7 & 11.5 & 14.5 & 19.6 & 27 & 39 & 62.4 & 200 \\
        $\tau_0$ (fm/$c$)        & 2.0  & 1.6  & 1.4  & 1.2  & 1.0  & 0.8  & 0.6  & 0.4  \\
        $K$                    & 2.3  & 2.5  & 2.6  & 2.9  & 2.8  & 2.5  & 2.8  & 2.0  \\
        $\sigma_{\eta_S}$      & 0.34 & 0.34 & 0.34 & 0.34 & 0.68 & 0.68 & 1.02 & 1.02 \\
        $\sigma_r$ (fm)        & 0.51 & 0.51 & 0.68 & 0.68 & 0.68 & 1.02 & 1.02 & 1.02 \\
    \end{tabular}
\end{table}

Each Smeared-\textsc{ampt} event is smeared onto a grid of $100 \times 100 \times 50$ points in $x \times y \times \eta_S$, centered at the origin and covering $-10~\mathrm{fm} \leq x, y \leq 10~\mathrm{fm}$ and $-5 \leq \eta_S \leq 5$, which corresponds to grid spacings $\Delta x = \Delta y = 0.2$~fm and $\Delta \eta_S = 0.2$. 

After Landau matching, the resulting energy density, flow velocity, and charge densities initialize the SPH particles in \textsc{praia}. The hydrodynamic evolution starts at the initial time $\tau_0$ listed in Table~\ref{tab:preeq-parameters} and is performed with time step $\Delta\tau = 0.05$~fm/$c$. The SPH smoothing length is $h = 0.5$~fm for $\sqrt{s_{NN}} \leq 19.6$~GeV, $h = 0.45$~fm for $\sqrt{s_{NN}} = 27$ and $39$~GeV, and $h = 0.4$~fm for $\sqrt{s_{NN}} = 62.4$ and $200$~GeV. We use the switching energy density $\epsilon_{SW} = 0.47$~GeV/fm$^3$ for all collision energies, tuned to reproduce the measured HBT radii. 

For each event, 200 particlization samples were generated using \textsc{BQSsampler}, and each of them was evolved 200 times with \textsc{smash}, resulting in a total of $4\times10^6$ samples per simulation setup. \textsc{smash} was run in list mode with hadronic collisions and resonance decays enabled, using a fixed time step $\Delta t = 10$~fm/$c$ and evolving the system up to $t = 1000$~fm/$c$, after which all remaining unstable particles were forced to decay. Statistical uncertainties were estimated with the jackknife method.

\subsection{Trajectories in the Phase Diagram}
\label{sec:results-trajectories}

\begin{figure}[!htpb]
    \centering
    \includegraphics[width=\linewidth]{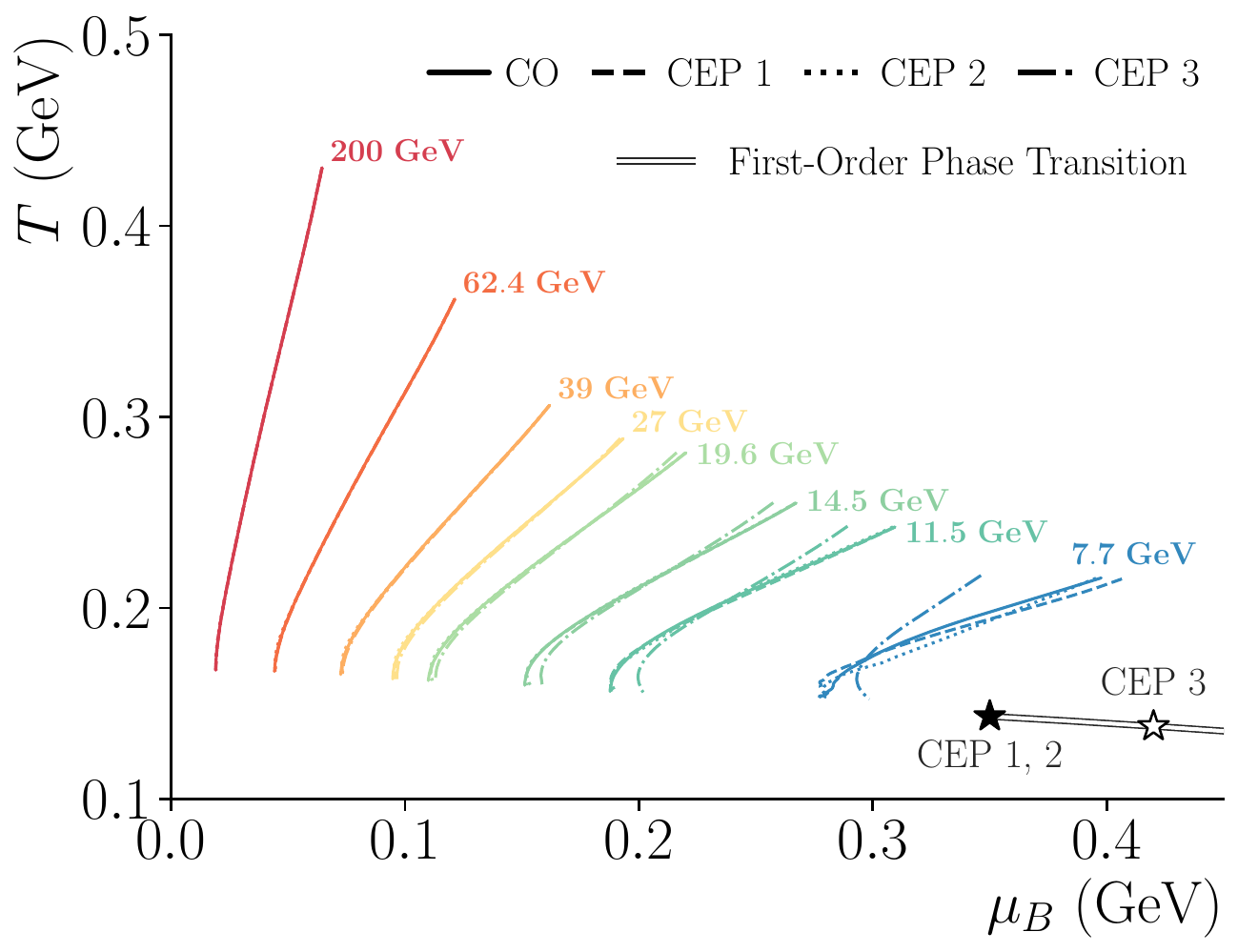}
    \caption{Trajectories in the $T$--$\mu_B$ plane of the center of the fluid for each simulated collision energy, in 0--5\% central collisions. Each event was evolved individually, and the trajectories were averaged at each time step. Colors and labels indicate the collision energy, and line styles indicate the equation of state (Table~\ref{tab:eos-parameters}). The filled star marks the critical point of CEP~1 and CEP~2, at $(T_{\rm C}, \mu_{B,\rm C}) = (143.2, 350)$~MeV, and the open star marks that of CEP~3, at $(138, 420)$~MeV. The double line is the first-order phase transition curve from Eq.~\eqref{eq:transition-curve}.} 
    \label{fig:trajectories}
\end{figure}

Figure~\ref{fig:trajectories} shows the trajectories of the center of the fluid in the phase diagram for each collision energy. Each event was evolved individually, and the trajectories were then averaged at each time step. For these averaged trajectories, incorporating the critical point produces no visible modification above $19.6$~GeV. At $\sqrt{s_{NN}} \leq 19.6$~GeV, the trajectories obtained with the CEP~3 equation of state deviate from the others, whereas CEP~1 and CEP~2 show visible changes only at 7.7~GeV. This is likely related to the location of the critical point and to the parameters $w$ and $\rho$, which control its region of influence. As shown in Fig.~\ref{fig:snb}, the $s/n_B$ curves for CEP~3 are more strongly distorted than those for CEP~1 and CEP~2 when compared with the crossover-only equation of state.

All trajectories pass through the crossover region, showing that, on average, the central region of the fluid is not affected by the first-order phase transition for any of the equations of state considered. This is because the values of $s/n_B$ reached at these collision energies are larger than that of the isentrope passing through the critical point, so that the trajectories pass on the crossover side of the phase diagram (see Fig.~\ref{fig:snb}).

\subsection{Bulk Properties and Flow}
\label{sec:results-bulk}

\begin{figure}[!htbp]
    \centering
    \subfloat[$dN_{\rm ch}/d\eta \times \eta$]{%
        \includegraphics[width=\linewidth]{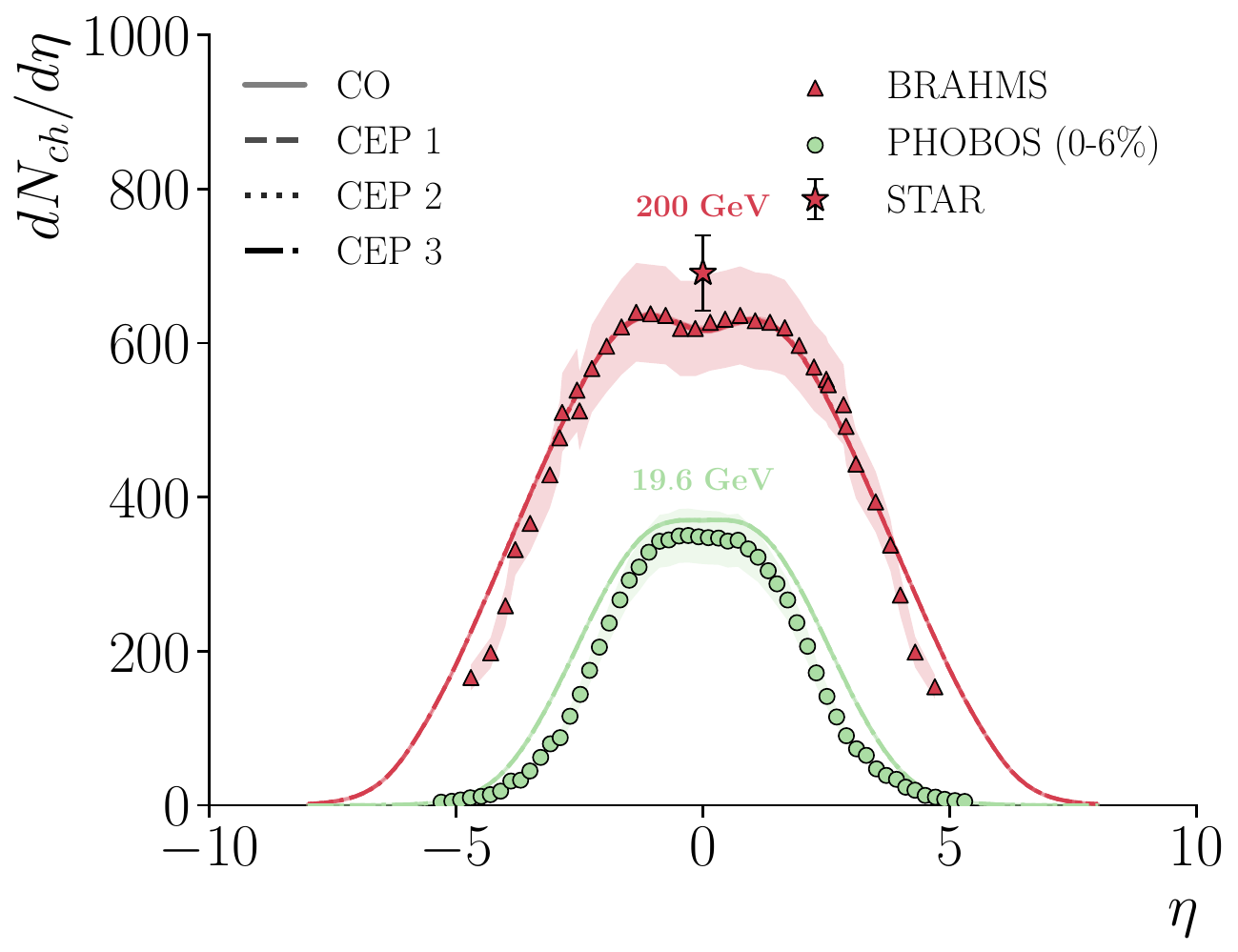}\label{fig:yields-dndeta}}\\
    \subfloat[$dN/dy$ and $dN_{\rm ch}/d\eta$ $\times \sqrt{s_{NN}}$]{%
        \includegraphics[width=\linewidth]{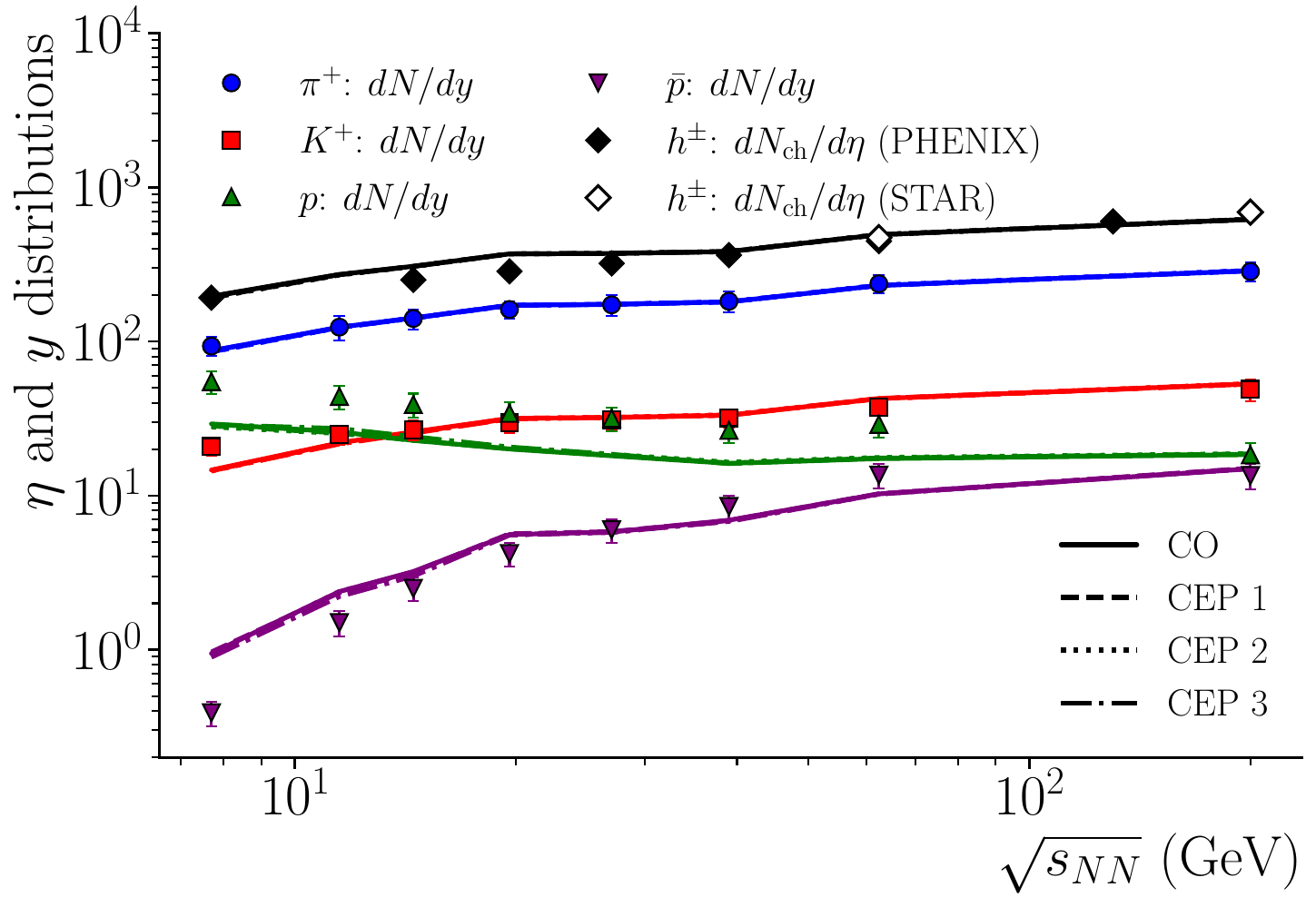}\label{fig:yields-dndy}}
    \caption{(a) Charged-particle pseudorapidity distributions $dN_{\rm ch}/d\eta$ at $\sqrt{s_{NN}} = 200$~GeV (red) and 19.6~GeV (green), compared with BRAHMS~\cite{BRAHMS:2001llo} and STAR~\cite{STAR:2008med} data at 200~GeV (0--5\%) and PHOBOS data~\cite{Back:2002wb} at 19.6~GeV (0--6\%). Shaded bands around the data indicate a 10\% uncertainty. (b) Midrapidity yields $dN/dy$ of $\pi^+$, $K^+$, $p$ and $\bar p$~\cite{STAR:2008med,PHENIX:2003iij,STAR:2017sal,STAR:2019vcp}, and charged-particle density $dN_{\rm ch}/d\eta$ from PHENIX~\cite{PHENIX:2015tbb} and STAR~\cite{STAR:2008med}, as a function of $\sqrt{s_{NN}}$ in the 0--5\% centrality class. In the simulations, $dN_{\rm ch}/d\eta$ is averaged over $|\eta|<0.5$. In both panels, curves are the simulation results, with bands showing the statistical uncertainty of the event average. Solid, dashed, dotted and dash-dotted curves correspond to the CO, CEP~1, CEP~2 and CEP~3 equations of state, respectively.}
    \label{fig:yields}
\end{figure}

\begin{figure*}[!htpb]
    \centering
    \includegraphics[width=\linewidth]{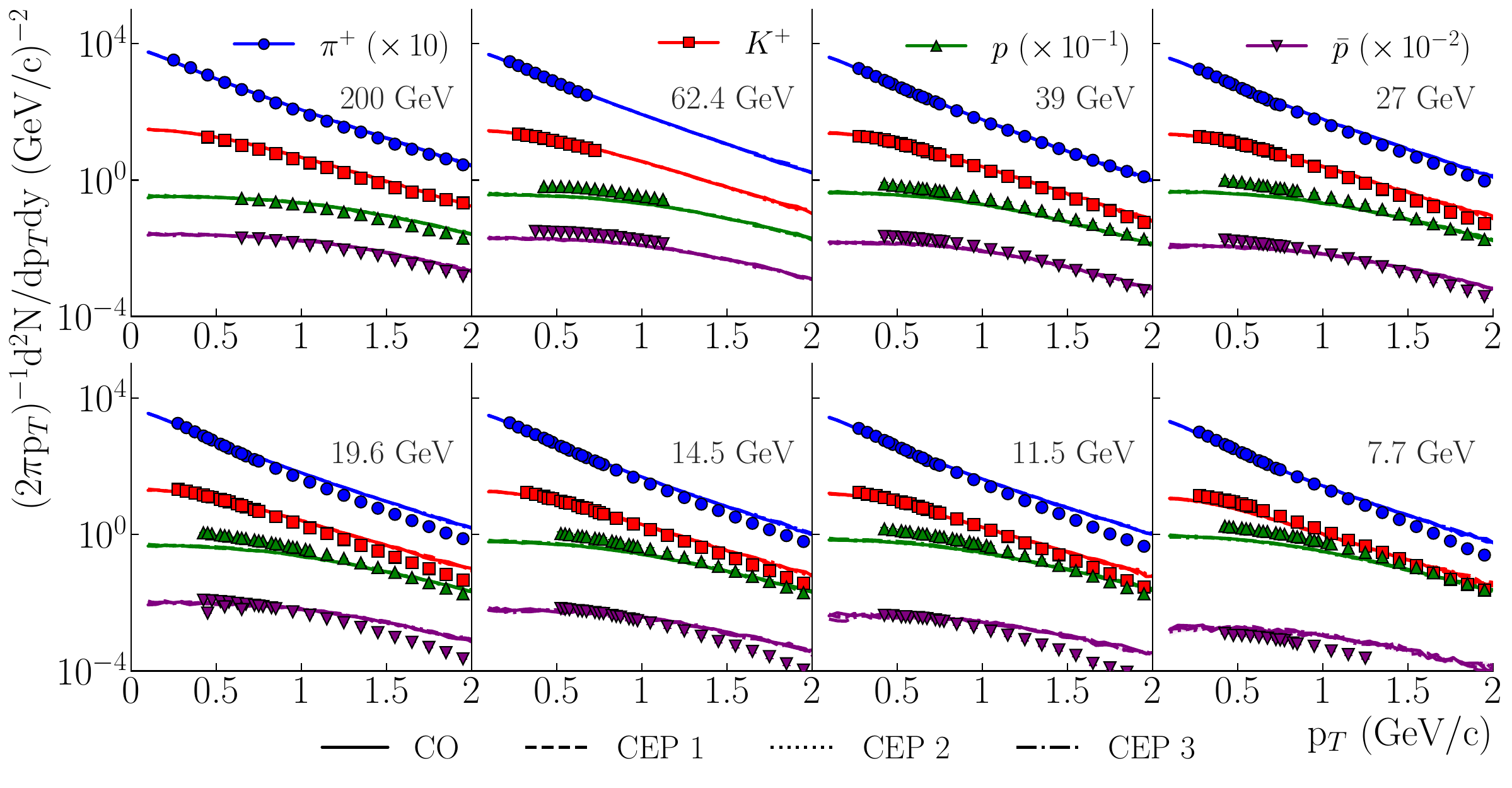}
    \caption{Transverse-momentum spectra for identified particles $\pi^+$ (blue circles), $K^+$ (red squares), $p$ (green triangles) and $\bar p$ (purple inverted triangles) in 0--5\% central $^{197}$Au+$^{197}$Au collisions for several $\sqrt{s_{NN}}$. Curves show the simulations and points the experimental data~\cite{STAR:2008med,PHENIX:2003iij,STAR:2017sal,STAR:2019vcp}. Solid, dashed, dotted and dash-dotted curves correspond to the CO, CEP~1, CEP~2 and CEP~3 equations of state, respectively. The spectra were obtained with the cut $|y| < 0.1$.}
    \label{fig:pt-spectra}
\end{figure*}

\begin{figure}[!htpb]
\centering 
\includegraphics[width=\linewidth]{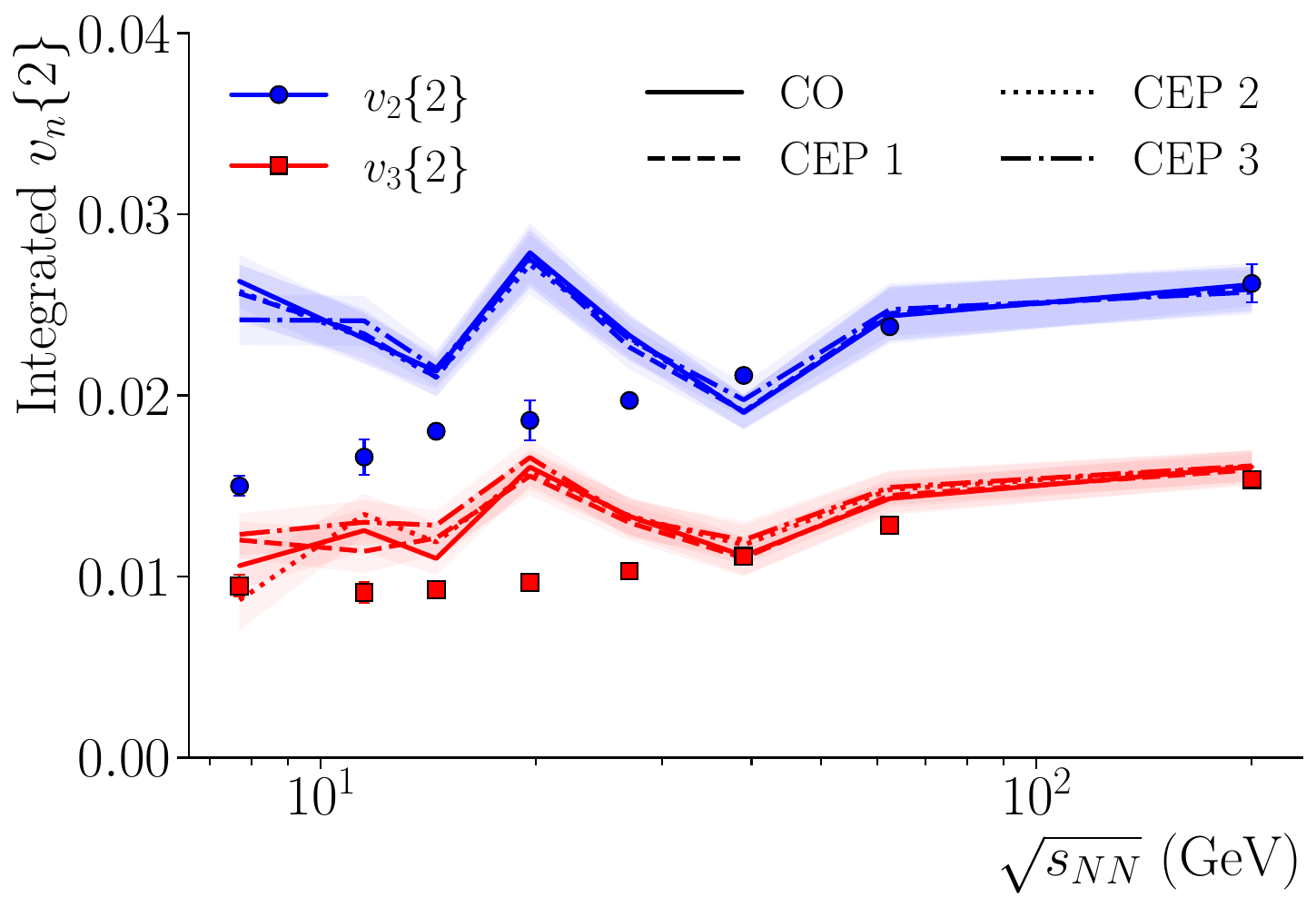}
\caption{Integrated anisotropic flow of charged particles, $v_2^{\mathrm{ch}}\{2\}$ (blue) and $v_3^{\mathrm{ch}}\{2\}$ (red), in 0--5\% central $^{197}$Au+$^{197}$Au collisions as a function of the collision energy $\sqrt{s_{NN}}$. The curves show the simulation results for the different equations of state (solid, dashed, dotted and dash-dotted curves for CO, CEP~1, CEP~2 and CEP~3, respectively), and the shaded bands indicate their statistical uncertainties. Experimental data are shown as circles for $v_2\{2\}$~\cite{STAR:2017idk} and squares for $v_3\{2\}$~\cite{STAR:2016vqt}. The cuts are $p_T > 0.2$~GeV/$c$ and $|\eta| < 1$. } 
\label{fig:vn}
\end{figure}

Before turning to the HBT radii, we present the bulk observables and anisotropic flow obtained with the parameters of Table~\ref{tab:preeq-parameters}. We show the charged-particle ($h^\pm$) pseudorapidity distributions $dN_{\rm ch}/d\eta$ (Fig.~\ref{fig:yields-dndeta})~\cite{BRAHMS:2001llo,STAR:2008med,Back:2002wb}, the charged-particle density at midrapidity and the identified-particle rapidity yields (Fig.~\ref{fig:yields-dndy})~\cite{PHENIX:2015tbb,STAR:2008med,PHENIX:2003iij,STAR:2017sal,STAR:2019vcp}, the identified-particle transverse-momentum spectra (Fig.~\ref{fig:pt-spectra})~\cite{STAR:2008med,PHENIX:2003iij,STAR:2017sal,STAR:2019vcp}, and the integrated anisotropic flow of charged particles from two-particle cumulants, $v_n\{2\}$ (Fig.~\ref{fig:vn})~\cite{STAR:2017idk,STAR:2016vqt}. Where applied, the kinematic cuts are given in the figure captions and match those of the experimental analyses. The parameters were determined with the CO equation of state and kept fixed in the simulations with the CEP~1, CEP~2 and CEP~3 equations of state.

The pseudorapidity distributions in Fig.~\ref{fig:yields-dndeta} show that, at both 200 and 19.6~GeV, the simulations reproduce the height of the plateau around midrapidity within the uncertainties of the data. At 200~GeV, the calculated $dN_{\rm ch}/d\eta$ follows the BRAHMS data up to $|\eta| \approx 3$, lies slightly below the STAR value at $\eta = 0$, and overestimates the data at larger $|\eta|$. At 19.6~GeV, the calculated distribution is wider than the PHOBOS data and overestimates them for $|\eta| \gtrsim 1.5$. The width of the distributions is therefore not fully captured, especially at the lower energy.

At midrapidity ($|y|<0.1$), the $\pi^+$ yields obtained from the simulations (Fig.~\ref{fig:yields-dndy}) agree with the experimental data at all energies, and the calculated $K^+$ yields also describe the data, except at $7.7$~GeV, where they are underestimated. The calculated proton yields reproduce the data only at $200$~GeV and are underestimated at all lower energies, by up to a factor of about two at $7.7$~GeV. For antiprotons, the calculated yields agree with the data from $200$ to $27$~GeV, but are overestimated at $\sqrt{s_{NN}} \leq 19.6$~GeV, with the largest deviation at $7.7$~GeV. The calculated $dN_{\rm ch}/d\eta$ agrees with the data at $7.7$ and $39$~GeV, is overestimated between $14.5$ and $27$~GeV and is underestimated at $200$~GeV. The simulations capture the overall energy dependence of the yields, namely the smooth decrease of the $\pi^+$, $K^+$, $\bar p$ and charged-particle yields with decreasing $\sqrt{s_{NN}}$ and the increase of the proton yield.

At $\sqrt{s_{NN}}=200$, $62.4$, $39$, and $27$~GeV, the $p_T$ spectra (Fig.~\ref{fig:pt-spectra}) of $\pi^+$, $K^+$, $p$, and $\bar p$ obtained from the simulations reproduce the experimental data within uncertainties up to $p_T = 2~\mathrm{GeV}/c$. At $\sqrt{s_{NN}}=19.6$, $14.5$, $11.5$, and $7.7$~GeV, the calculated $\pi^+$ and $K^+$ spectra still describe the data up to $p_T \sim 1.25~\mathrm{GeV}/c$, while the calculated $p$ and $\bar p$ spectra are harder than the measured ones, underestimating the data at low $p_T$ and overestimating them at higher $p_T$. This effect is stronger for $\bar p$, and at $7.7$~GeV the calculated $\bar p$ spectrum lies above the data over the whole $p_T$ range. The description of the $p$ and $\bar p$ spectra is a known difficulty for hydrodynamic and hybrid models, both at BES energies~\cite{Cimerman:2023hjw,Rathod:2025gvj} and at the top RHIC energy~\cite{Hirayama:2022jhv}. These discrepancies may come from the amount of baryon stopping in the initial state, which sets the net-baryon density at midrapidity, the absence of baryon diffusion in the hydrodynamic evolution, the limited support of the equation of state at large $\mu_B$, and the treatment of chemical freeze-out, which mainly affects the antiproton yields.

For the integrated charged-particle flow (Fig.~\ref{fig:vn}), the $v_2^{\rm ch}\{2\}$ obtained from the simulations agrees with the STAR data at $200$ and $62.4$~GeV, is slightly below the data at $39$~GeV and slightly above the data at $27$~GeV, and is overestimated at $\sqrt{s_{NN}} \leq 19.6$~GeV. The calculated $v_3^{\rm ch}\{2\}$ describes the data between $200$ and $39$~GeV, but overestimates them at $\sqrt{s_{NN}} \leq 27$~GeV. This is consistent with a recent analysis indicating that a specific shear viscosity increasing with $\mu_B$ may be necessary~\cite{Shen:2023awv}.

For the $p_T$ spectra, midrapidity yields and integrated flow, no significant differences were observed between the simulations with and without a critical point, so the discussion above applies equally to the CEP~1, CEP~2, and CEP~3 equations of state. This is consistent with the mean trajectories in Fig.~\ref{fig:trajectories}. At all energies, the central region of the fluid evolves through the crossover region and does not reach the critical points or the first-order transition line, where the equations of state differ the most. 

\subsection{Pion Femtoscopy}
\label{sec:results-femtoscopy}

\begin{figure*}[!htpb]
    \centering
    \includegraphics[width=\linewidth]{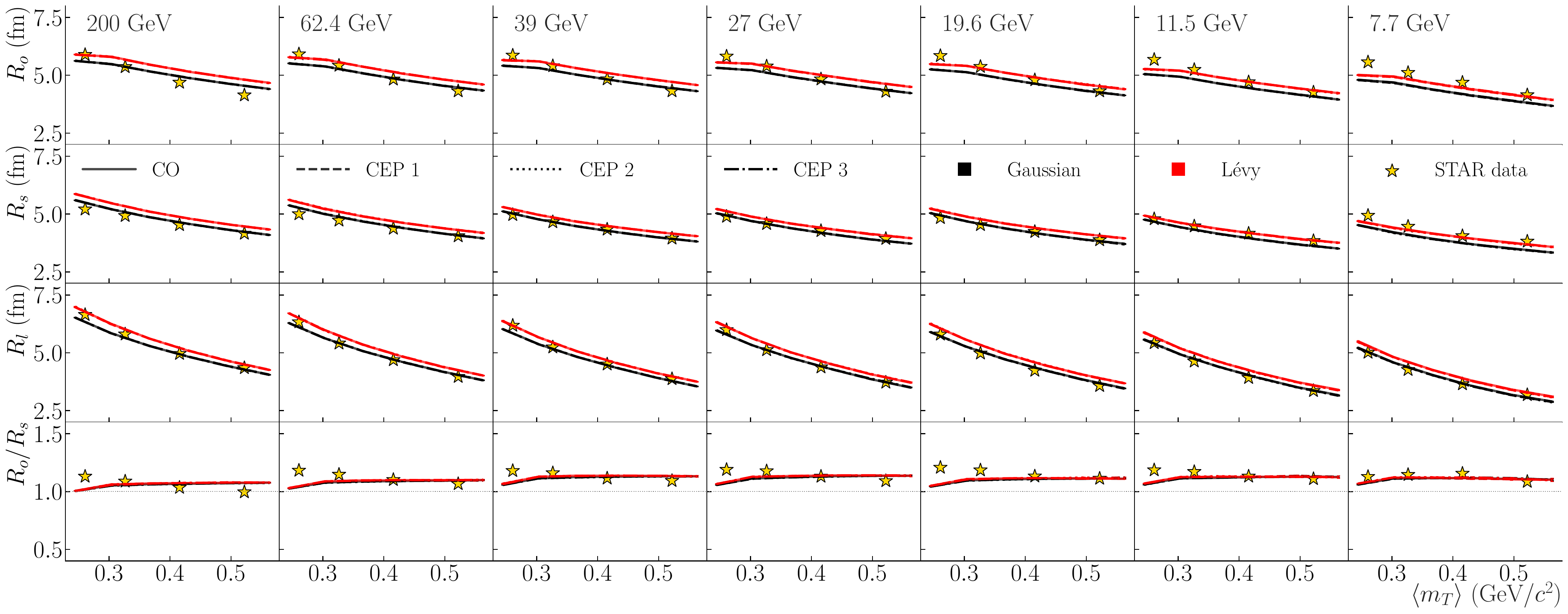}
    \caption{HBT radii $R_o$, $R_s$, $R_l$ and the ratio $R_o/R_s$ as a function of $\langle m_T \rangle$, obtained from Gaussian (black curves) and Lévy (red curves) fits to the correlation functions, for collision energies from $\sqrt{s_{NN}} = 200$ to 7.7~GeV (left to right). Solid, dashed, dotted and dash-dotted curves correspond to the CO, CEP~1, CEP~2 and CEP~3 equations of state, respectively. Stars denote the STAR experimental data~\cite{STAR:2014shf}.}
    \label{fig:hbt-radii}
\end{figure*}

\begin{figure*}[!htpb]
    \centering
    \includegraphics[width=\linewidth]{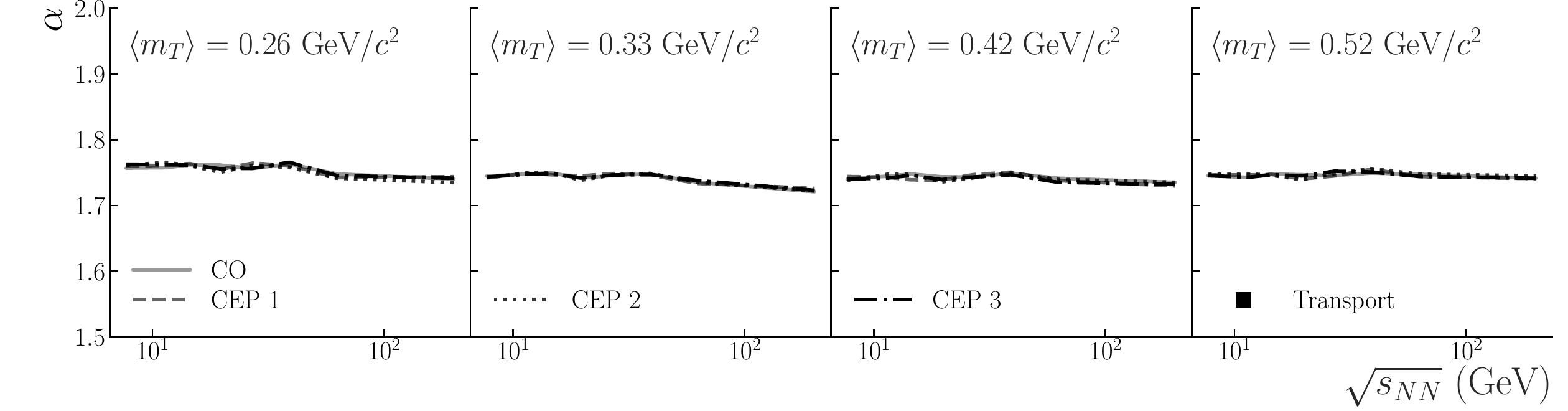}
    \caption{Values of the Lévy index $\alpha$ obtained from the Lévy fit as a function of $\sqrt{s_{NN}}$, for four $\langle m_T \rangle$ bins (0.26, 0.33, 0.42 and 0.52~GeV/$c^2$, from left to right). Solid, dashed, dotted and dash-dotted curves correspond to the CO, CEP~1, CEP~2 and CEP~3 equations of state, respectively.}
    \label{fig:alpha}
\end{figure*}

We calculate the three-dimensional correlation functions $C(k_T,q_o,q_s,q_l)$ from Eq.~\eqref{eq:correlation-function} for same-sign pion pairs ($\pi^+\pi^+ +\pi^-\pi^-$) in the Bertsch--Pratt decomposition and the LCMS (Sec.~\ref{sec:femtoscopy}). From them, we extract the radii $R_o(k_T)$, $R_s(k_T)$, and $R_l(k_T)$, the correlation strength $\lambda(k_T)$, and, for Lévy fits, the index $\alpha$, through a three-dimensional fit with Eq.~\eqref{eq:levy-fit}.

Pions are selected with the cuts $|y| < 0.5$ and $0.15 < p_T < 0.8~{\rm GeV}/c$, as in the STAR BES analysis~\cite{STAR:2014shf}. Since \textsc{smash} propagates particles up to the final time of the simulation, the positions recorded in the output do not necessarily coincide with the emission points relevant for the correlation analysis. We therefore back-propagate each particle from $t_{\rm final}$ to its emission time $t_{\rm emit}$ with the velocity $\vec{p}/p^0$. The resulting positions are the space-time points of the particle's last interaction or formation, which enter the phase $Q_{ij}\cdot \delta x_{ij}$ of the correlation function.

\subsubsection*{HBT Radii}

\begin{figure*}[!htpb]
    \centering
    \includegraphics[width=\linewidth]{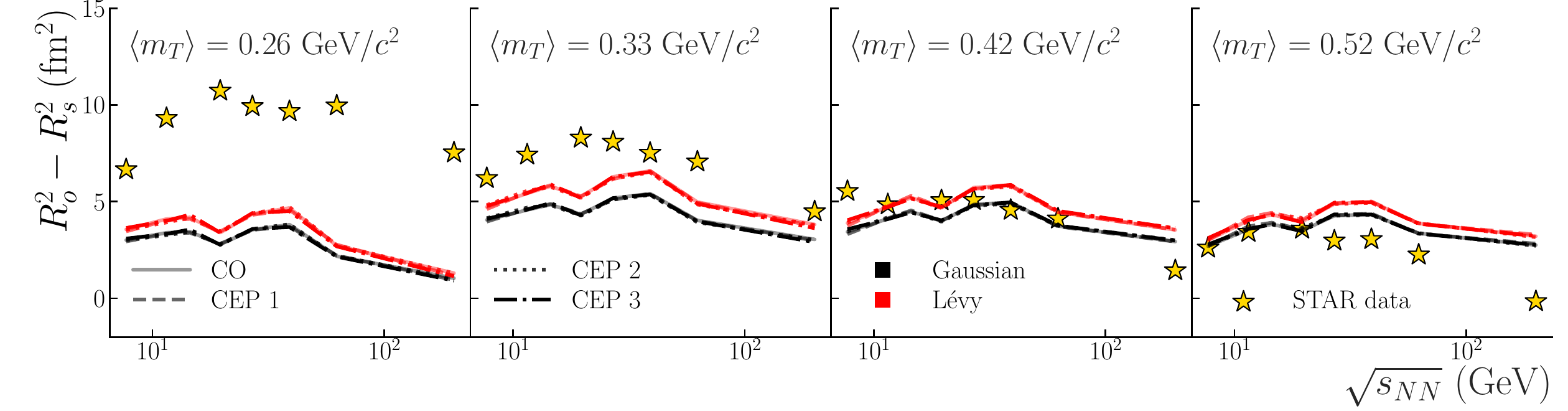}
    \caption{$R_o^2 - R_s^2$ as a function of $\sqrt{s_{NN}}$ for four $\langle m_T \rangle$ bins (0.26, 0.33, 0.42 and 0.52~GeV/$c^2$, from left to right), obtained from Gaussian (black curves) and Lévy (red curves) fits to the correlation functions. Solid, dashed, dotted and dash-dotted curves correspond to the CO, CEP~1, CEP~2 and CEP~3 equations of state, respectively. Stars denote the STAR experimental data~\cite{STAR:2014shf}.}
    \label{fig:rout-rside-diff}
\end{figure*}

\begin{figure*}[!htpb]
    \centering
    \includegraphics[width=\linewidth]{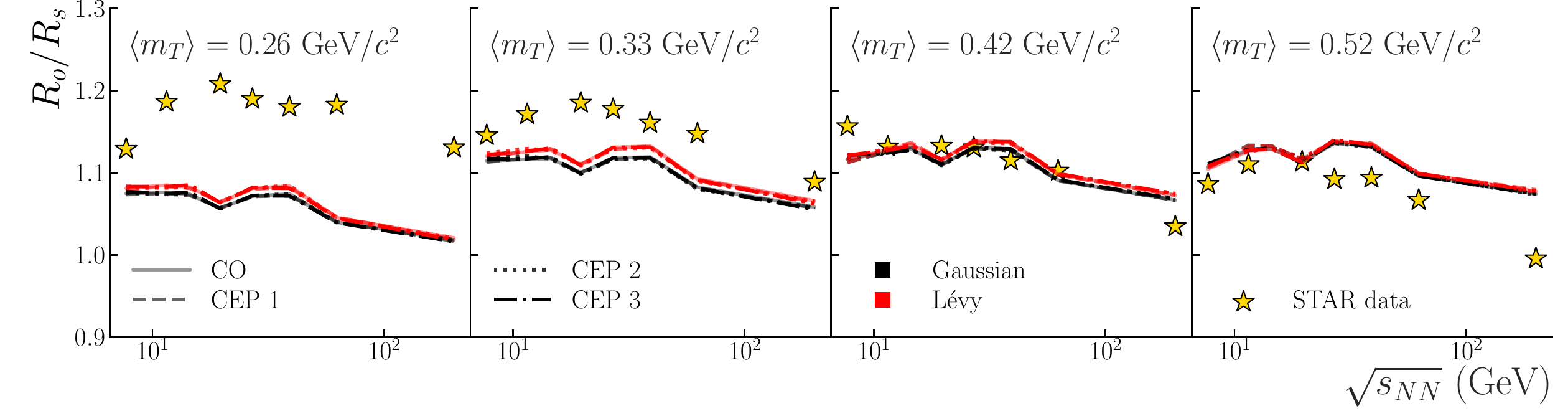}
    \caption{$R_o/R_s$ as a function of $\sqrt{s_{NN}}$ for four $\langle m_T \rangle$ bins (0.26, 0.33, 0.42 and 0.52~GeV/$c^2$, from left to right), obtained from Gaussian (black curves) and Lévy (red curves) fits to the correlation functions. Solid, dashed, dotted and dash-dotted curves correspond to the CO, CEP~1, CEP~2 and CEP~3 equations of state, respectively. Stars denote the STAR experimental data~\cite{STAR:2014shf}.}
    \label{fig:rout-rside-ratio}
\end{figure*}

The HBT radii extracted from Gaussian fits, with the Lévy index fixed at $\alpha = 2$, and from Lévy fits, with $\alpha$ treated as a free parameter, are shown in Fig.~\ref{fig:hbt-radii} as functions of $\langle m_T \rangle = \sqrt{m_\pi^2 + k_T^2}$, together with the STAR data~\cite{STAR:2014shf}, which were also obtained with Gaussian fits. A comparison of the quality of the two fits is given in Appendix~\ref{app:chi2}.

Overall, the HBT radii extracted from Gaussian fits reproduce the decreasing trend with increasing $\langle m_T \rangle$ observed in the STAR data. Since no STAR measurements of HBT radii are available at $\sqrt{s_{NN}} = 14.5$~GeV, this energy is not shown. For clarity, error bars are omitted from the figures. However, when the experimental uncertainties are taken into account, with systematic uncertainties of approximately $9.5\%$ for $R_o$, $6.5\%$ for $R_s$ and $7\%$ for $R_l$~\cite{STAR:2014shf}, our results are compatible with the data. At $\sqrt{s_{NN}} = 7.7$~GeV, the calculated $R_o$ and $R_s$ systematically underestimate the data but remain within the experimental uncertainties. The ratio $R_o/R_s$ is also consistent with the data within uncertainties. The radii extracted from Lévy fits lie systematically above the Gaussian ones, with the same dependence on $\langle m_T \rangle$, while the ratio $R_o/R_s$ coincides with that from Gaussian fits.

Figure~\ref{fig:alpha} shows the Lévy index $\alpha$ as a function of the collision energy for different $\langle m_T \rangle$ bins. Most values fall in the range $1.7$--$1.8$ and are stable across $\langle m_T \rangle$ and collision energy, indicating a consistent shape of the pion source in the simulations. This deviation from the Gaussian limit ($\alpha = 2$) mainly rescales the HBT radii by a nearly common factor, which cancels in ratios such as $R_o/R_s$ but not in differences such as $R_o^2-R_s^2$. 

These values lie far above the value $\alpha \lesssim 0.5$ conjectured for pions emitted near the critical point, and show no sensitivity to the inclusion of a critical point in the equation of state. Calculations of $\alpha$ with an equation of state containing a critical point have been identified as an essential step to assess this possibility~\cite{Huang:2025edi}. Our results show that, at BES energies and for the configurations considered here, the critical equation of state and the critical scaling of the bulk viscosity do not modify the shape of the pion source. A direct test of the conjecture, which relates $\alpha$ to the power-law spatial correlations of the order parameter~\cite{Csorgo:2005it,Csorgo:2008ayr}, would additionally require the dynamical evolution of critical fluctuations~\cite{Stephanov:2017ghc} and their conversion into particle correlations at particlization~\cite{Pradeep:2022eil}, which is beyond the scope of this work.

None of the equations of state incorporating a critical point produces appreciable changes in the HBT radii or in $\alpha$ relative to the crossover-only equation of state, for either Gaussian or Lévy fits. This is consistent with the behavior of the average trajectories in the phase diagram shown in Fig.~\ref{fig:trajectories}.

\subsubsection*{$R_o^2 - R_s^2$ and $R_o/R_s$}

Figures~\ref{fig:rout-rside-diff} and~\ref{fig:rout-rside-ratio} show $R_o^2 - R_s^2$ and $R_o/R_s$, respectively, as functions of $\sqrt{s_{NN}}$ for the values of $\langle m_T \rangle$ used in Ref.~\cite{STAR:2014shf}. As in Fig.~\ref{fig:hbt-radii}, the experimental uncertainties are omitted for clarity.

Although the calculated curves do not pass exactly through the experimental points, the simulation results are compatible with the data once statistical and systematic uncertainties are taken into account. The simulations underestimate both observables at the lowest $\langle m_T \rangle$, with better agreement at higher $\langle m_T \rangle$. Some deviations remain, particularly at $\sqrt{s_{NN}}=200$~GeV. For $R_o^2-R_s^2$, the calculations qualitatively reproduce some features of the nonmonotonic energy dependence at the higher $\langle m_T \rangle$ values, exhibiting a shallow maximum at intermediate collision energies. However, they do not reproduce the pronounced enhancement observed in the data at the lowest $\langle m_T \rangle$, where the calculated values decrease monotonically with energy. For $R_o/R_s$, the simulations broadly follow the decrease observed in the data above the region of the maximum, although the calculated energy dependence is generally weaker. Lévy fits give systematically larger values of $R_o^2-R_s^2$ than Gaussian fits.

As for the individual HBT radii, neither observable shows significant differences between the crossover-only equation of state and the three equations of state with a critical point. For the collision energies and configurations studied here, these quantities carry no clear signature of the critical point.

\subsubsection*{$\lambda(k_T)$ Parameter}

\begin{figure}[!htpb]
    \centering
    \includegraphics[width=\linewidth]{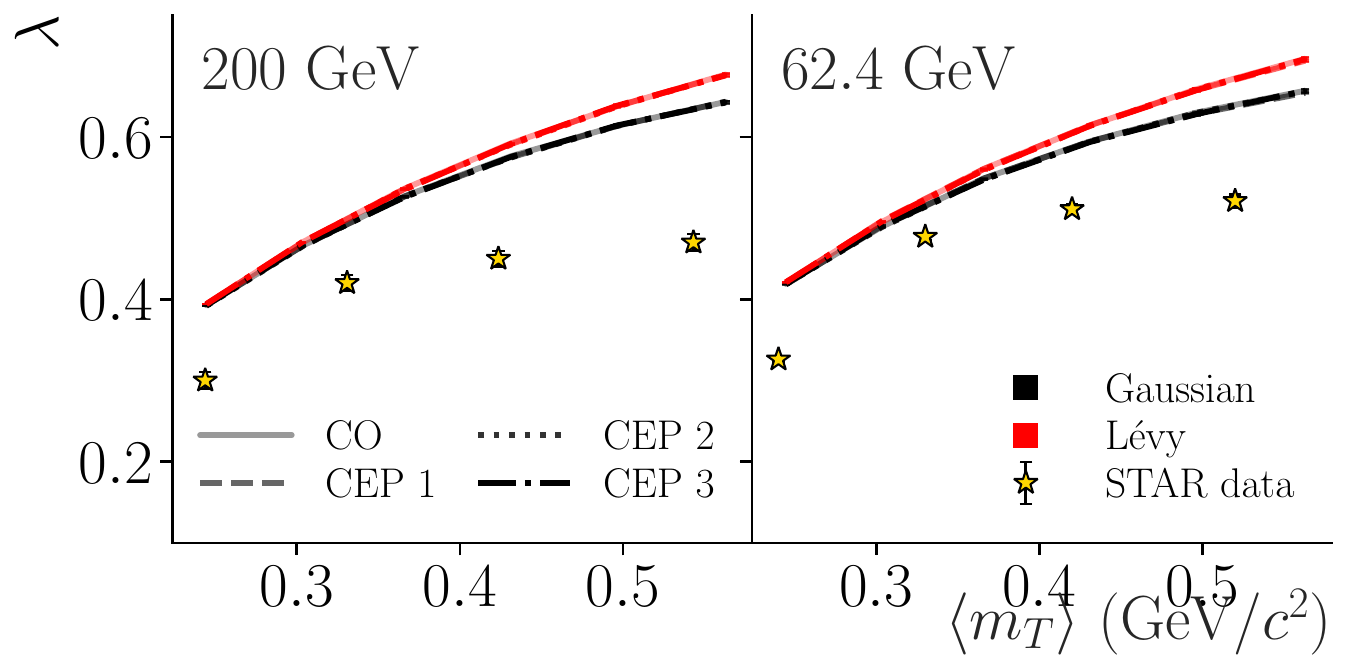}
    \caption{Parameter $\lambda$ as a function of $\langle m_T \rangle$ at $\sqrt{s_{NN}} = 200$ (left) and 62.4~GeV (right), obtained from Gaussian (black curves) and Lévy (red curves) fits. Solid, dashed, dotted and dash-dotted curves correspond to the CO, CEP~1, CEP~2 and CEP~3 equations of state, respectively. Stars denote the STAR experimental data~\cite{STAR:2004qya,STAR:2009fks}.}
    \label{fig:lambda-mt}
\end{figure}

In HBT interferometry, the emitted pions are usually split into a core and a halo. Core pions contribute directly to the regions of homogeneity, and their emission source is well described by a Gaussian. Halo pions, on the other hand, distort the effective source, so its shape is no longer Gaussian. Although $\lambda(k_T)$ is also affected by long-lived resonance decays, partial coherence, final-state interactions, particle misidentification, finite momentum resolution, and binning effects~\cite{Padula:2004ba}, it can be understood as a measure of the fraction of core pions relative to the total pion population~\cite{Wiedemann:1999qn,Csorgo:1994in},
\begin{equation}
    \lambda = \left(\frac{N_{\rm core}}{N_{\rm core}+N_{\rm halo}}\right)^2.
    \label{eq:lambda-core-halo}
\end{equation}
Figure~\ref{fig:lambda-mt} shows $\lambda$ as a function of $\langle m_T \rangle$ from Gaussian and Lévy fits, compared with the STAR data at $\sqrt{s_{NN}} = 200$ and $62.4$~GeV~\cite{STAR:2004qya,STAR:2009fks}, which were obtained with Gaussian fits. Only at these two energies has $\lambda$ been reported as a function of $\langle m_T \rangle$. For the BES energies, it is available only at a single $k_T$, as discussed below.

At both collision energies, $\lambda$ from Gaussian fits increases monotonically with $\langle m_T \rangle$, reproducing the trend of the STAR data but remaining systematically above them. At the lowest $\langle m_T \rangle$, Gaussian and Lévy fits yield very similar values of $\lambda$, but the Lévy values grow slightly faster with increasing $\langle m_T \rangle$. Within the \textit{core--halo} interpretation, the larger values of $\lambda$ extracted from Lévy fits correspond to a larger effective fraction of pions attributed to the core. Both this larger $\lambda$ and the larger radii in Fig.~\ref{fig:hbt-radii} arise because the Lévy shape, with a sharper peak and longer tails than a Gaussian, extrapolates to a higher intercept and a larger length scale when fitted to the same correlation function. As for the other observables, no significant differences are observed between the equations of state. At 200~GeV, the error bars of $\lambda$ in Ref.~\cite{STAR:2004qya} include statistical and systematic uncertainties, while at 62.4~GeV the systematic uncertainty is estimated to be below 10\%~\cite{STAR:2009fks}. Given these uncertainties, the calculations are consistent with the data only at intermediate values of $\langle m_T \rangle$.
\begin{figure}[!htpb]
    \centering
    \includegraphics[width=\linewidth]{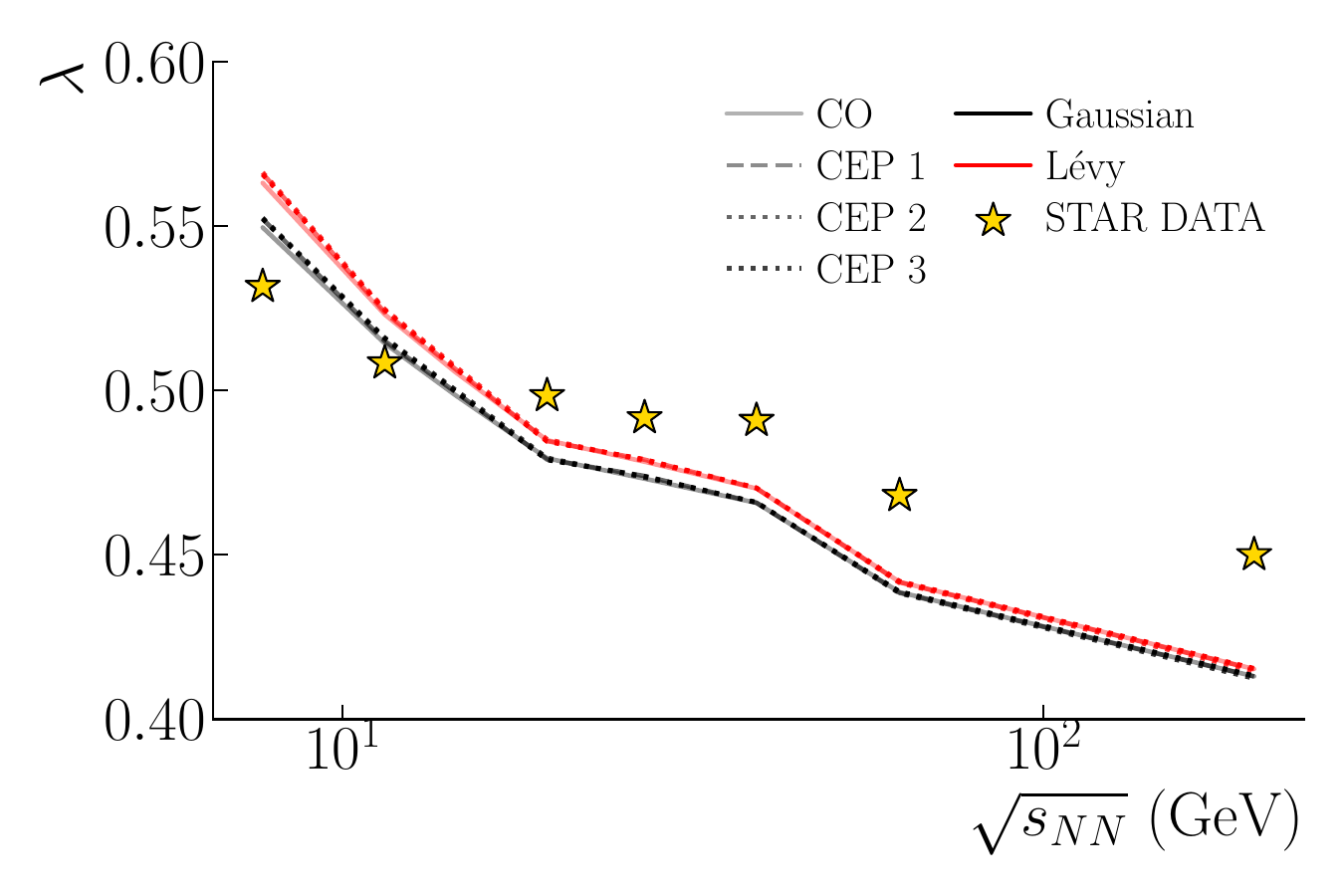}
    \caption{Parameter $\lambda$ as a function of $\sqrt{s_{NN}}$ at $\langle k_T \rangle \simeq 0.22$~GeV/$c$, obtained from Gaussian (black curves) and Lévy (red curves) fits to the correlation functions. Solid, dashed, dotted and dash-dotted curves correspond to the CO, CEP~1, CEP~2 and CEP~3 equations of state, respectively. Stars denote the STAR experimental data~\cite{STAR:2014shf}.}
    \label{fig:lambda-energy}
\end{figure}

Figure~\ref{fig:lambda-energy} shows $\lambda$ as a function of $\sqrt{s_{NN}}$ at $\langle k_T \rangle \simeq 0.22$~GeV/$c$, compared with the STAR data~\cite{STAR:2014shf}. The simulations reproduce the decrease of $\lambda$ with increasing collision energy, although this decrease is steeper in the model. The calculations lie slightly above the data at the lowest energies and below them for $\sqrt{s_{NN}} \gtrsim 19.6$~GeV. As in Fig.~\ref{fig:lambda-mt}, Lévy fits give slightly larger values of $\lambda$ than Gaussian fits. At 200 and 62.4~GeV~\cite{STAR:2014shf}, the values measured in the Beam Energy Scan are higher than those of Refs.~\cite{STAR:2004qya,STAR:2009fks}, which the collaboration attributes to a reduced electron contamination of the pion sample after an additional particle-identification cut. This may explain why the simulations lie above the data in Fig.~\ref{fig:lambda-mt} but below them here. Since systematic uncertainties for $\lambda$ are not reported in the Beam Energy Scan analysis~\cite{STAR:2014shf}, a more quantitative comparison is not possible.
Again, no significant differences are observed between the crossover-only equation of state and those incorporating a critical point, consistent with the average trajectories in Fig.~\ref{fig:trajectories}.

\subsection{Femtoscopy at Switching and after Decays}
\label{sec:results-stages}

\begin{figure*}[!htpb]
    \centering
    \includegraphics[width=\linewidth]{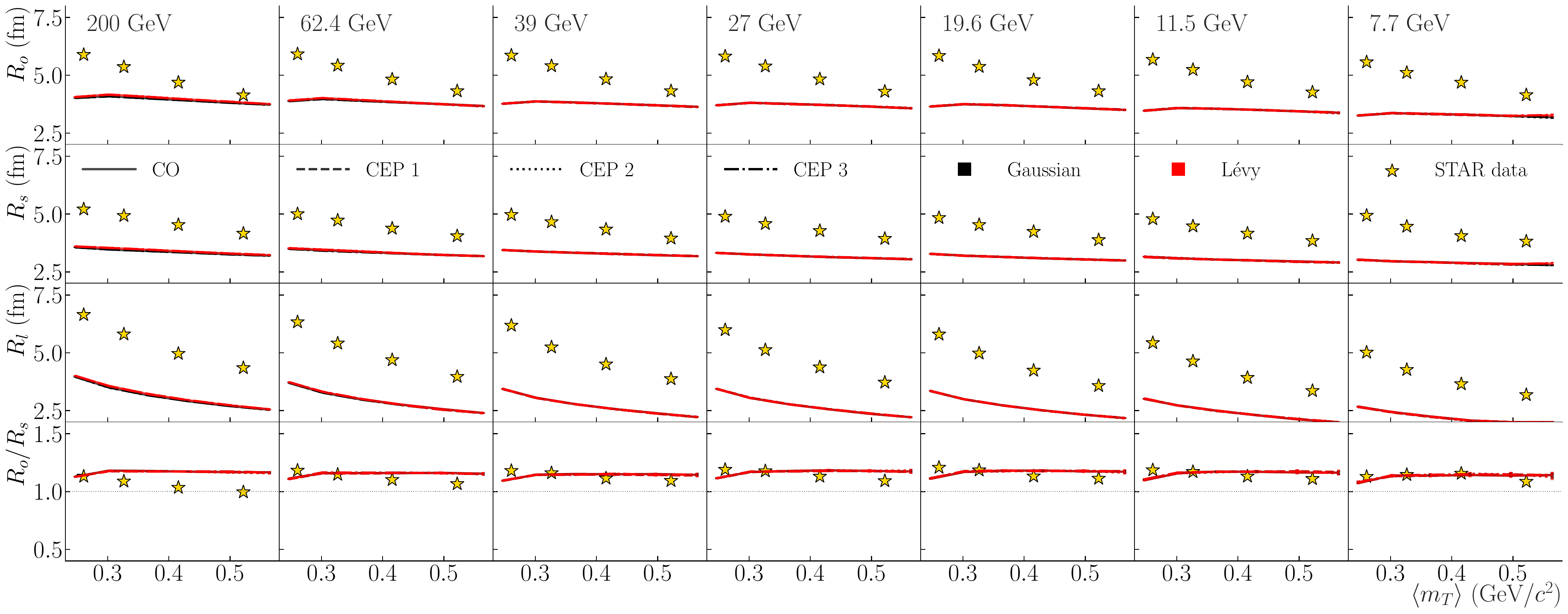}
    \caption{HBT radii and $R_o/R_s$ as a function of $\langle m_T \rangle$, calculated from pions at particlization, directly after switching, for collision energies from $\sqrt{s_{NN}} = 200$ to 7.7~GeV (left to right). The radii were obtained from Gaussian (black curves) and Lévy (red curves) fits to the correlation functions. Solid, dashed, dotted and dash-dotted curves correspond to the CO, CEP~1, CEP~2 and CEP~3 equations of state, respectively. STAR data~\cite{STAR:2014shf} are shown for reference.}
    \label{fig:hbt-radii-switching}
\end{figure*}

\begin{figure*}[!htpb]
    \centering
    \includegraphics[width=\linewidth]{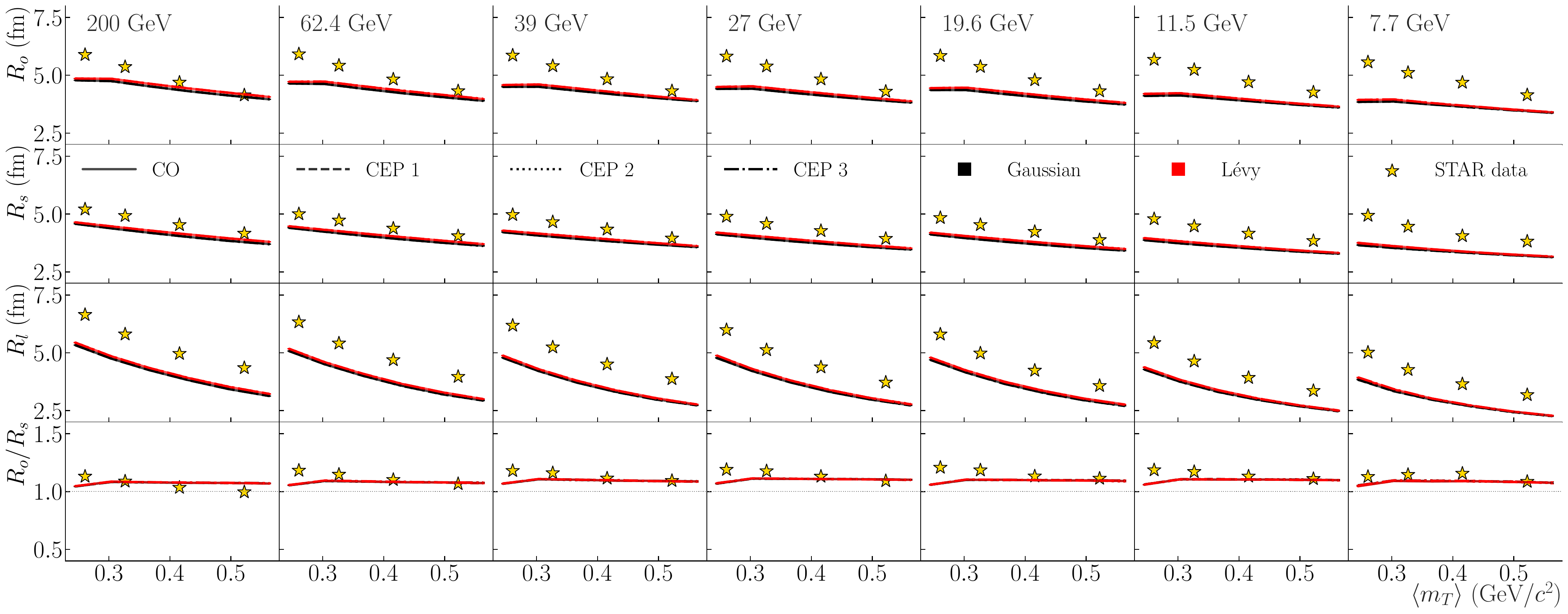}
    \caption{HBT radii and $R_o/R_s$ as a function of $\langle m_T \rangle$, calculated from pions after resonance decays, without hadronic rescattering, for collision energies from $\sqrt{s_{NN}} = 200$ to 7.7~GeV (left to right). The radii were obtained from Gaussian (black curves) and Lévy (red curves) fits to the correlation functions. Solid, dashed, dotted and dash-dotted curves correspond to the CO, CEP~1, CEP~2 and CEP~3 equations of state, respectively. STAR data~\cite{STAR:2014shf} are shown for reference.}
    \label{fig:hbt-radii-decays}
\end{figure*}

\begin{figure*}[!htbp]
    \centering
    \includegraphics[width=\linewidth]{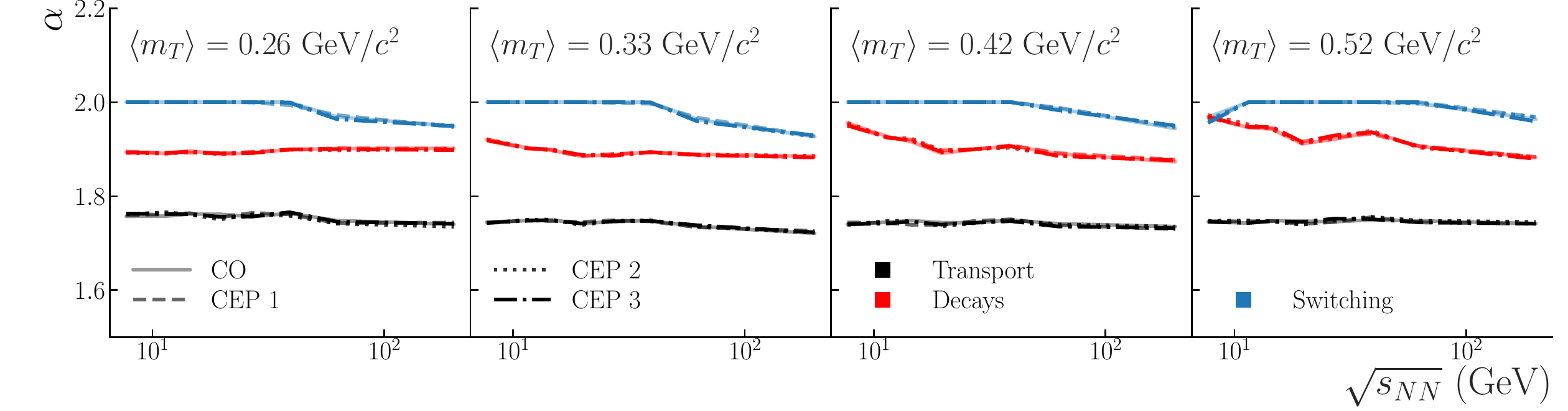}
    \caption{Lévy index $\alpha$ as a function of $\sqrt{s_{NN}}$ for four $\langle m_T \rangle$ bins (0.26, 0.33, 0.42 and 0.52~GeV/$c^2$, from left to right), extracted from Lévy fits to the correlation functions of pions emitted at the switching hypersurface (blue), after resonance decays without hadronic rescattering (red), and after the full hadronic transport (black). The solid, dashed, dotted and dash-dotted curves correspond to the CO, CEP~1, CEP~2 and CEP~3 equations of state, respectively.}
    \label{fig:alpha-stages}
\end{figure*}

So far, we have analyzed the simulations after the full hadronic afterburner. Since no effects of the critical point were found in the femtoscopic observables, a natural question is whether such effects are washed out by hadronic rescattering and resonance decays. To address it, we recalculated the HBT radii at two earlier stages, (1) directly after particlization at the switching hypersurface, without resonance decays or hadronic rescattering, and (2) after resonance decays, but without hadronic rescattering. The resulting HBT radii are shown in Figs.~\ref{fig:hbt-radii-switching} and~\ref{fig:hbt-radii-decays}, and the corresponding values of the Lévy index $\alpha$ in Fig.~\ref{fig:alpha-stages}.

At both stages, the radii are systematically smaller than those obtained after the full hadronic transport (Fig.~\ref{fig:hbt-radii}) and lie below the STAR data, with the largest deviation for $R_l$. The radii increase from the switching hypersurface to the stage with resonance decays, and increase further with hadronic rescattering, so that both stages contribute to the final size of the homogeneity regions. At the switching hypersurface, $R_o$ and $R_s$ depend only weakly on $\langle m_T \rangle$, while $R_l$ decreases clearly. The decreasing trend of $R_o$ and $R_s$ becomes more pronounced after resonance decays and hadronic rescattering. The ratio $R_o/R_s$ is approximately $1.15$ and nearly independent of $\langle m_T \rangle$ at the switching hypersurface, and is reduced by resonance decays and, at low $\langle m_T \rangle$, further by hadronic rescattering, which brings it closer to the data at the higher $\langle m_T \rangle$ values. In contrast with the results after the full transport, the radii extracted from Lévy and Gaussian fits are nearly identical at these two stages.

The Lévy index shows a clear ordering between the three stages (Fig.~\ref{fig:alpha-stages}). At the switching hypersurface, $\alpha \approx 2$ for most collision energies and $\langle m_T \rangle$ bins, indicating a nearly Gaussian source, with only a slight decrease at the highest energies. Resonance decays reduce $\alpha$ to approximately $1.9$, and hadronic rescattering reduces it further to $1.7$--$1.8$. The deviation from a Gaussian source shape therefore builds up during the hadronic stage, through resonance decays and rescattering, consistent with the non-critical mechanisms discussed in Refs.~\cite{Csanad:2024hva,Kincses:2024lnv}. This also explains why the Lévy and Gaussian fits yield nearly the same radii at the earlier stages, where $\alpha$ is close to 2.

As after the full transport, no significant differences are observed between the crossover-only equation of state and those incorporating a critical point at either stage, in the HBT radii or in $\alpha$. Therefore, the absence of critical-point signals in the final-state femtoscopic observables is not caused by the hadronic stage washing them out. Such signals are already absent at the switching hypersurface. This is consistent with the average trajectories in Fig.~\ref{fig:trajectories}, which pass on the crossover side of the phase diagram at these collision energies, so that the hydrodynamic evolution itself is only weakly affected by the critical point.

\section{Conclusions and Outlook}
\label{sec:conclusions}

In this work, we investigated pion femtoscopy in central $^{197}$Au+$^{197}$Au collisions at $\sqrt{s_{NN}} = 7.7$--$200$~GeV using the event-by-event hybrid model Smeared \textsc{ampt} + \textsc{praia} + \textsc{BQSsampler} + \textsc{smash}. We considered four equations of state from the BEST Collaboration, one featuring a smooth crossover and three incorporating a critical point in the 3D Ising universality class with different locations and mapping parameters, together with a critical scaling of the bulk viscosity. With parameters adjusted to the rapidity distributions, the model provides a reasonable description of the identified-particle yields, transverse-momentum spectra and integrated anisotropic flow, with the known difficulties in describing protons and antiprotons and the elliptic flow at the lowest energies, establishing a phenomenological basis for the investigation of femtoscopic observables.

The HBT radii extracted from three-dimensional Gaussian fits reproduce the dependence on transverse mass observed in the STAR Beam Energy Scan data and are compatible with the measurements within experimental uncertainties, with the switching energy density adjusted to the measured radii. Lévy fits yield radii systematically larger than the Gaussian ones, with the same dependence on $\langle m_T \rangle$ and nearly the same ratio $R_o/R_s$, and describe the simulated correlation functions better, with values of $\chi^2/\mathrm{ndf}$ about a factor of two smaller (Appendix~\ref{app:chi2}). The extracted Lévy indices lie predominantly in the range $\alpha \simeq 1.7$--$1.8$, with only a weak dependence on collision energy, transverse mass and equation of state, far above the value conjectured for pions emitted near a critical point.

We further investigated the collision-energy dependence of $R_o^2-R_s^2$ and $R_o/R_s$, which have been considered possible probes of the emission duration and of the QCD phase transition, as well of the critical point. The simulations exhibit a weak nonmonotonic behavior of $R_o^2-R_s^2$ at intermediate collision energies for the higher transverse-mass intervals, even with the crossover-only equation of state, whereas the pronounced enhancement observed experimentally at the lowest transverse mass is not reproduced. This suggests that a nonmonotonic energy dependence of $R_o^2-R_s^2$ does not, by itself, require the presence of a critical point or a first-order phase transition. The correlation strength $\lambda$ reproduces the increase with transverse mass observed at 200 and 62.4~GeV and the decrease with collision energy observed in the Beam Energy Scan, although the model lies above the former data and shows a steeper energy dependence than the latter. Lévy fits yield systematically larger values of $\lambda$ at higher transverse masses.

No appreciable differences between the equations of state were found in any of the femtoscopic observables, despite the differences in their thermodynamic properties and the critical scaling of the bulk viscosity. The same holds for the radii and Lévy indices obtained at the switching hypersurface and after resonance decays, showing that the absence of critical-point signals is not caused by the hadronic stage washing them out, as they are already absent at particlization. The comparison between the stages also shows that the source is nearly Gaussian at the switching hypersurface, with $\alpha \approx 2$, and that the deviation from a Gaussian shape builds up through resonance decays and hadronic rescattering. The absence of critical-point effects is consistent with the average hydrodynamic trajectories in the $(T,\mu_B)$ plane. At these collision energies, the values of $s/n_B$ are larger than that of the isentrope passing through the critical point, so that the trajectories pass on the crossover side of the phase diagram, and visible deviations from the crossover-only case appear only at $\sqrt{s_{NN}} \leq 19.6$~GeV, mainly for CEP~3.

We also performed two additional tests at $\sqrt{s_{NN}} = 7.7$~GeV, whose results are not shown here. Separating the events with the largest and the smallest values of $s/n_B$, since the latter have trajectories closer to the critical point, produced no visible differences between the HBT radii obtained with the different equations of state in either group. Lowering the switching energy density from $\epsilon_{SW} = 0.47$ to $0.3$~GeV/fm$^3$, which extends the hydrodynamic evolution to lower temperatures, also produced no visible differences in the radii. A similar conclusion was reached for the spectra and flow coefficients of hadrons in a hydrodynamic model with a critical point included through the equation of state and the scaling of the transport coefficients~\cite{Singh:2022fvu}. Our results therefore do not constitute evidence against the existence of a critical point, but indicate that, for the collision energies and critical-point configurations considered here, pion femtoscopy in this hybrid model shows no measurable sensitivity to it.

Several directions may improve the sensitivity of this approach. First, lower collision energies, accessible in the fixed-target program of the Beam Energy Scan and at future facilities such as NICA and FAIR, produce systems with smaller values of $s/n_B$, whose trajectories may pass close to the critical point or cross the first-order transition line, where the equations of state differ the most. Second, different parametrization of the transport coefficients, together with baryon diffusion, may improve the description of the bulk observables at the lowest energies. In addition to that, especially at the lowest beam energies, the finite time the nuclei take to pass through each other should be taken into account. This can be done by assigning string formation times and positions in AMPT~\cite{Lin:2017lcj,Lin:2021mdn}, combined with a dynamical initialization in which energy, momentum and conserved charges are deposited into the fluid through source terms~\cite{Okai:2017ofp,Shen:2017bsr,Du:2018mpf,Pala:2026hjq}. Third, a direct test of the conjectured relation between the Lévy index and the critical exponent $\eta$ would require the dynamical evolution of critical fluctuations~\cite{Stephanov:2017ghc} and their conversion into correlations between the emitted particles at particlization~\cite{Pradeep:2022eil}, which are not included in the present framework. Finally, a direct analysis of the space-time structure of the simulated pion emission function, separating the contributions of the emission duration, of space-time correlations and of collective flow to $R_o^2-R_s^2$, as well as the role of hadronic rescattering in the non-Gaussian tails of the source, may help clarify the physical origin of the nonmonotonic behavior of femtoscopic observables and their potential as probes of the QCD phase diagram.

\begin{acknowledgments}
The authors thank Mike Lisa, Christopher Plumberg, and Sandra Padula for discussions on interferometry, and Gabriel Denicol and Jonatan Sola for the development of the \textsc{praia} code. V.~S.~F. acknowledges financial support from FAPESP under grants 2024/07064-9 and 2020/08937-5. K.~P.~P. acknowledges financial support from FAPESP grants 2024/08903-4 and 2020/15893-4. A.~V.~G. acknowledges support from CNPq through the INCT-FNA grant 408419/2024-5, the Universal Grant 405458/2025-8 and the National Laboratory for Scientific Computing (LNCC/MCTI, Brazil), through the ambassador program (UFGD, subproject SADFT), for providing HPC resources of the SDumont supercomputer. F.~G. acknowledges support from INCT-FNA grant 464898/2014-5. All authors are grateful for FAPESP support through grant 2018/24720-6.
\end{acknowledgments}
\appendix

\section{Goodness of fit of the Gaussian and L\'evy fits}
\label{app:chi2}

In this appendix, we compare the quality of the Gaussian and L\'evy fits to the simulated three-dimensional correlation functions. For each fit, we compute
\begin{equation}
    \small
    \frac{\chi^2}{\mathrm{ndf}} = \frac{1}{N_{\rm bins}-N_{\rm par}}\sum_{\rm bins}\left[\frac{C(q_o,q_s,q_l)-C_{\rm fit}(q_o,q_s,q_l)}{\sigma_C(q_o,q_s,q_l)}\right]^2,
    \label{eq:chi2}
\end{equation}
where the sum runs over the $N_{\rm bins}$ bins of the $(q_o,q_s,q_l)$ grid included in the fit, $N_{\rm par}$ is the number of fit parameters (four for the Gaussian fit and five for the L\'evy fit), and $\sigma_C$ is the statistical uncertainty of the correlation function, estimated from the numerator and denominator of Eq.~\eqref{eq:correlation-function}. Tables~\ref{tab:chi2-transport}, \ref{tab:chi2-decays} and~\ref{tab:chi2-switching} list the mean value of $\chi^2/\mathrm{ndf}$ over the $k_T$ bins for each collision energy and equation of state, after the full hadronic transport, after resonance decays without hadronic rescattering, and at the switching hypersurface, respectively.

After the full hadronic transport, the L\'evy fits yield values of $\chi^2/\mathrm{ndf}$ about a factor of two smaller than the Gaussian fits, with a ratio between them of 0.46--0.54 for all collision energies and equations of state. After resonance decays, the improvement is smaller, with ratios of 0.83--0.88, and at the switching hypersurface the two fits give nearly identical values, with ratios of 0.99--1.01. This ordering follows that of the L\'evy index in Fig.~\ref{fig:alpha-stages}. At the switching hypersurface, $\alpha \approx 2$ and the L\'evy fit reduces to the Gaussian one, whereas the deviation from a Gaussian source shape builds up through resonance decays and, mainly, hadronic rescattering. At each stage and collision energy, the values of $\chi^2/\mathrm{ndf}$ are nearly the same for all equations of state, consistent with the absence of critical-point effects on the source shape discussed in Sec.~\ref{sec:results}.

The absolute values of $\chi^2/\mathrm{ndf}$ are well above unity and, at each stage, increase with the collision energy, as the number of pion pairs in each $k_T$ bin grows. Since $\sigma_C$ is only an approximate estimate of the statistical uncertainty of the simulated correlation functions, these absolute values are not used as a measure of the fit quality. Both fits, however, are applied to the same correlation functions with the same uncertainties, so that an overall misestimate of $\sigma_C$ cancels in the ratio between their values of $\chi^2/\mathrm{ndf}$, which is the quantity used here to compare them. 

\begin{table}[!htbp]
    \centering
    \caption{Mean $\chi^2/\mathrm{ndf}$ over the $k_T$ bins of the Gaussian (G) and Lévy (L) fits to the three-dimensional correlation functions of pions after the full hadronic transport.}
    \label{tab:chi2-transport}
    \begin{tabular}{c|cc|cc|cc|cc}
        \hline
        & \multicolumn{2}{c|}{CO} & \multicolumn{2}{c|}{CEP~1} & \multicolumn{2}{c|}{CEP~2} & \multicolumn{2}{c}{CEP~3} \\
        $\sqrt{s_{NN}}$ (GeV) & G & L & G & L & G & L & G & L \\
        \hline
        200 & 22.5 & 10.3 & 22.2 & 10.2 & 22.3 & 10.2 & 22.3 & 10.2 \\
        62.4 & 19.0 & 9.4 & 19.4 & 9.4 & 19.2 & 9.4 & 19.1 & 9.2 \\
        39 & 15.9 & 8.6 & 15.7 & 8.3 & 15.8 & 8.5 & 15.8 & 8.4 \\
        27 & 15.7 & 8.1 & 15.3 & 7.9 & 15.5 & 8.0 & 15.6 & 8.1 \\
        19.6 & 14.7 & 7.2 & 14.8 & 7.0 & 15.2 & 7.2 & 14.8 & 7.1 \\
        14.5 & 12.3 & 6.2 & 12.4 & 6.2 & 12.3 & 6.2 & 12.2 & 6.1 \\
        11.5 & 10.8 & 5.3 & 10.7 & 5.3 & 10.4 & 5.2 & 10.5 & 5.2 \\
        7.7 & 7.5 & 3.6 & 7.4 & 3.6 & 7.3 & 3.5 & 7.1 & 3.4 \\
        \hline
    \end{tabular}
\end{table}

\begin{table}[!htbp]
    \centering
    \caption{Mean $\chi^2/\mathrm{ndf}$ over the $k_T$ bins of the Gaussian (G) and Lévy (L) fits to the three-dimensional correlation functions of pions after resonance decays, without hadronic rescattering.}
    \label{tab:chi2-decays}
    \begin{tabular}{c|cc|cc|cc|cc}
        \hline
        & \multicolumn{2}{c|}{CO} & \multicolumn{2}{c|}{CEP~1} & \multicolumn{2}{c|}{CEP~2} & \multicolumn{2}{c}{CEP~3} \\
        $\sqrt{s_{NN}}$ (GeV) & G & L & G & L & G & L & G & L \\
        \hline
        200 & 39.2 & 33.5 & 39.3 & 33.6 & 39.2 & 33.5 & 39.1 & 33.2 \\
        62.4 & 30.0 & 26.0 & 30.0 & 26.0 & 30.4 & 26.2 & 30.4 & 26.3 \\
        39 & 22.2 & 19.5 & 22.2 & 19.4 & 22.3 & 19.6 & 22.4 & 19.7 \\
        27 & 21.4 & 18.4 & 21.5 & 18.6 & 21.6 & 18.6 & 21.9 & 18.9 \\
        19.6 & 19.2 & 16.0 & 19.1 & 16.0 & 19.5 & 16.4 & 18.9 & 15.9 \\
        14.5 & 14.6 & 12.6 & 14.7 & 12.7 & 14.5 & 12.6 & 14.8 & 12.8 \\
        11.5 & 11.7 & 10.0 & 11.9 & 10.2 & 11.7 & 10.1 & 11.6 & 9.9 \\
        7.7 & 6.7 & 5.8 & 6.4 & 5.5 & 6.3 & 5.4 & 6.3 & 5.4 \\
        \hline
    \end{tabular}
\end{table}

\begin{table}[!htbp]
    \centering
    \caption{Mean $\chi^2/\mathrm{ndf}$ over the $k_T$ bins of the Gaussian (G) and Lévy (L) fits to the three-dimensional correlation functions of pions at the switching hypersurface.}
    \label{tab:chi2-switching}
    \begin{tabular}{c|cc|cc|cc|cc}
        \hline
        & \multicolumn{2}{c|}{CO} & \multicolumn{2}{c|}{CEP~1} & \multicolumn{2}{c|}{CEP~2} & \multicolumn{2}{c}{CEP~3} \\
        $\sqrt{s_{NN}}$ (GeV) & G & L & G & L & G & L & G & L \\
        \hline
        200 & 23.4 & 23.2 & 23.2 & 23.0 & 23.5 & 23.3 & 23.4 & 23.2 \\
        62.4 & 16.3 & 16.3 & 16.4 & 16.5 & 16.5 & 16.5 & 16.7 & 16.8 \\
        39 & 10.8 & 10.9 & 10.8 & 10.8 & 10.9 & 11.0 & 11.0 & 11.1 \\
        27 & 10.3 & 10.4 & 10.3 & 10.3 & 10.2 & 10.2 & 10.3 & 10.3 \\
        19.6 & 8.6 & 8.7 & 8.5 & 8.6 & 8.4 & 8.5 & 8.8 & 8.9 \\
        14.5 & 6.0 & 6.1 & 6.2 & 6.2 & 5.9 & 5.9 & 5.9 & 6.0 \\
        11.5 & 4.2 & 4.2 & 4.2 & 4.2 & 4.3 & 4.3 & 4.1 & 4.1 \\
        7.7 & 2.0 & 2.0 & 2.0 & 2.0 & 2.0 & 2.0 & 2.0 & 2.0 \\
        \hline
    \end{tabular}
\end{table}
\clearpage          
\bibliography{ref} 
\end{document}